\documentclass[AER,reviewmode]{AEA}

\usepackage{amssymb,amsthm}
\usepackage{xcolor}
\usepackage{mathrsfs}
\usepackage{geometry}
\usepackage{setspace}
\draftSpacing{1.5}
\usepackage{booktabs}
\usepackage{graphicx}
\usepackage{pgfplots}
\pgfplotsset{compat=1.18}
\usepgfplotslibrary{groupplots}
\usepackage[colorlinks=true,linkcolor=blue,citecolor=blue,urlcolor=blue]{hyperref}
\usepackage{enumitem}
\usepackage{tabularx}
\usepackage{longtable}
\usepackage{placeins}

\usepackage[authoryear,round]{natbib}
\setcitestyle{aysep={},yysep={;}}
\usepackage{etoolbox}
\newtheorem{theorem}{Theorem}

\newtheorem{lemma}{Lemma}

\theoremstyle{definition}

\newtheorem{axiom}{Axiom}
\theoremstyle{remark}
\newtheorem{remark}{Remark}
\newtheorem{example}{Example}

\AtEndEnvironment{remark}{\hfill$\blacksquare$}
\AtEndEnvironment{example}{\hfill$\blacksquare$}

\newcommand{\email}[1]{\href{mailto:#1}{#1}}

\newif\ifrailanonymous
\ifdefined\RailAnonymous\railanonymoustrue\else\railanonymousfalse\fi
\newcommand{\vc}{\mathbf{c}}
\newcommand{\vQ}{\mathbf{Q}}
\newcommand{\colheading}[1]{\multicolumn{1}{c}{#1}}
\newcommand{\tripset}{\mathcal{I}}
\makeatletter
\patchcmd{\LT@makecaption}{\reset@font}{\reset@font\captionstyle\captionsize}{}{}
\patchcmd{\LT@makecaption}{#1{#2: }#3}{#1{#2}#3}{}{}
\patchcmd{\LT@makecaption}{#1{#2: }#3}{#1{#2}#3}{}{}
\patchcmd{\@maketitle}{\pagestyle{headings}}{\pagestyle{plain}}{}{}
\patchcmd{\@maketitle}{\thispagestyle{titlepage}}{\thispagestyle{plain}}{}{}
\patchcmd{\@maketitle}
  {{\authorsize\textit{By \ }\textsc{\@author}\par}}
  {\ifrailanonymous\else{\authorsize\textit{By \ }\textsc{\@author}\par}\fi}{}{}
\renewcommand\p@subsubsection{\thesection.\thesubsection.}
\let\mainsection\section
\makeatother
\begin{document}

\title{Degressive Pricing: Theory and Evidence from China's Railways}
\shortTitle{Degressive Pricing}
\ifrailanonymous
\author{}
\else
\author{Peng Liu and Sijia Xu\thanks{Liu: School of Economics and Management, East China Normal University (email: \email{pliu@fem.ecnu.edu.cn}); Xu: School of Business, East China University of Science and Technology (email: \email{si.jia@live.com}). Authors are listed alphabetically by surname. We thank Shurojit Chatterji and Huaxia Zeng for their helpful comments and suggestions.}}
\fi

\begin{abstract}\singlespacing\hyphenpenalty=10000
	China's 1997 railway pricing rules prescribe degressive pricing. We show that this principle, together with scale consistency and fare boundedness, characterizes a family of power rules on lines with at least four stops. A trip's share of the full-route fare equals its cost share raised to a common exponent between zero and one. This single parameter summarizes degression in fare schedules. We analyze over two million published fares in China and find that degression is markedly weaker for high-speed second class than for conventional hard seats. Within service categories, sleepers consistently exhibit stronger degression than seats.
\end{abstract}

\maketitle
\pagestyle{plain}
\thispagestyle{plain}

\phantomsection\label{sec:introduction}

How should passenger fares vary with trip distance?
The question concerns the relative payment burdens of passengers traveling different distances along shared railway infrastructure.
Railway fare regulations often combine commercial considerations with principles governing these relative burdens.

Article~14 of China's 1997 \textit{Railway Passenger Transport Pricing Rules} \citep*{railway1997} states that passenger fares ``are based on a per-person per-kilometer rate, and are determined according to the travel distance and different train equipment conditions, adopting a \textbf{degressive-with-distance} method''.
Distance degression requires the fare per kilometer to be nonincreasing with trip distance.

The degressive principle raises a natural question: \textbf{what pricing formulas are compatible with this requirement}, as well as other basic normative desiderata?
More importantly, how much flexibility remains once these requirements are imposed?

To study this question, we model a railway line as a sequence of $n$ segments with exogenous segment costs, and define a pricing rule as a mapping from cost vectors to trip-level fares.
Segment costs may differ across segments due to terrain, construction costs, or traffic density, but their determination is exogenous to the pricing problem.
For our analysis of relative fares, we assume that there is at least one intermediate stop, i.e., $n\ge2$.

Our approach follows the axiomatic tradition of cost sharing and fair allocation \citep*{moulin2004fair,thomson2011fair}.
We impose three axioms on the pricing rule.
\textbf{Degressive Pricing}, motivated by China's railway regulations, requires more costly trips to carry no higher fare per unit of cost.
\textbf{Scale Consistency} requires two fares to change by the same proportion when the corresponding trip costs change by the same proportion. The common fare adjustment need not equal the cost adjustment. For example, suppose a change in maintenance costs doubles the cost of each of two trips. If one fare rises by 50 percent, so must the other.
\textbf{Fare Boundedness} requires the fare for any part of the route to be no greater than the full-route fare.

Our main theoretical result (Theorem~\ref{thm:main}) shows that on a line with at least three segments ($n \ge 3$, or at least two intermediate stops), the three axioms jointly characterize a one-parameter family of relative fare schedules. Each trip's fare relative to the full-route fare equals its cost share raised to a common power $\alpha \in [0,1]$.
The exponent governs the degree of degression. A value of one gives fares proportional to trip costs, while a value of zero gives the same fare to every trip. Intermediate values allow fares to rise with cost, but less than proportionally.
For a line with exactly one intermediate stop ($n=2$), Theorem~\ref{thm:n2} shows that the axioms admit a larger family of rules.

Within the power family, the exponent has a direct distributional interpretation. When cost is proportional to distance, a lower exponent raises the fare per kilometer on short trips relative to that on long trips. Because the full-route fare remains unrestricted under our characterization, the pricing authority can make this distributional choice independently of the overall fare level.

Scale Consistency links two trips across two cost vectors in a single condition.
To clarify its normative content, we decompose it into two simpler axioms.
Under Relative Scale Invariance, multiplying all segment costs by a common factor leaves relative fares unchanged.
Under Independence of Irrelevant Costs, the ratio of two fares must remain unchanged when the costs of both trips stay fixed.
This decomposition yields an alternative characterization of the same power family (Theorem~\ref{thm:alt}).

The characterization thus provides a benchmark for fare design as well as a parameter for comparing the degree of degression across observed fare schedules.

China's rail pricing system is particularly well suited for this empirical exercise.
Since the reform announced in 2015 and effective in 2016 \citep*{ndrc2015}, high-speed services covered by the reform\footnote{In the service designations used in our October 2026 sample, G denotes high-speed multiple-unit (MU) services, D other MU services, and C intercity MU services connecting neighboring cities or urban regions. T, Z, and K denote express, direct express, and fast services, respectively; purely numeric codes denote ordinary passenger services. S denotes suburban services and Y tourist services \citep*{chinarailway2023,chinarailway2024codes}. We group G, D, and C services as ``high-speed services'' and T, Z, K, and numeric-code services as ``conventional services.'' See Section~\ref{sec:data-new} for details on sample construction and coverage by category.} have operated under a pricing framework that distinguishes each trip's \textbf{published fare}, i.e., the operator's undiscounted benchmark, from its \textbf{actual selling price}, at which tickets are sold subject to demand-driven discounts.
Conventional hard seats and hard sleepers remain subject to government price regulation, whereas conventional soft seats and soft sleepers also have enterprise-set published and discounted fares \citep*{ndrc2016,ndrc2021pricing}.

We match published fares and timetables from China's official 12306 platform to route mileage from Lulutong, a third-party railway timetable database. Using distance as a proxy for trip cost, we estimate the degree of degression from 2,032,961 published seat- and berth-specific fares.

The two benchmark seat products, second class on high-speed services and hard seats on conventional services, reveal different approaches to charging for longer trips. High-speed fares are nearly proportional to distance, so passengers pay approximately the same price per kilometer across trip lengths. Conventional hard-seat fares give longer trips a substantially greater reduction in the price per kilometer. Replacing distance with scheduled travel time preserves our main empirical conclusions about these two benchmark products. The contrast is consistent with the different roles of the two products following the pricing reform. High-speed services operate on more commercial terms, while regulated conventional hard seats provide an affordable basic travel option \citep*{ndrc2015,ndrc2021pricing}. Stronger degression accords with this public-service role by reducing the relative per-kilometer burden on passengers who need to travel farther.

To understand the variation within these broad groups, we next examine service composition and the nature of the products offered. Comparing services within a common range of route lengths narrows the difference between intercity C services and G and D services, indicating that the comparison is sensitive to the routes represented. Fares are also closer to proportionality on services with more scheduled stops, alongside a declining share of C and numeric-code services, which exhibit stronger degression in their respective groups.

Product comparisons reveal a different distinction. The main G and D seat classes have similar degrees of degression, indicating that an upgrade in seating need not change how fares respond to additional distance. Sleepers, however, exhibit substantially stronger degression in both high-speed and conventional categories. On D services, the estimated exponent is 0.984 for second-class seats and about 0.495 for first- and second-class sleepers; on K services, it is 0.832 for hard seats and 0.526--0.545 for hard sleepers. Comparing seats and sleepers on services offering both products narrows some gaps but leaves substantial differences, so service composition alone does not account for the contrast. One possible explanation for the remaining differences is that sleeping accommodation includes additional services, such as bedding, whose charges may vary little with distance. A fixed charge for these services would contribute proportionally more to a short-trip fare, lowering the distance elasticity of the total sleeper fare.

The paper also makes a methodological point. Axiomatic characterizations in normative economics are sometimes criticized for being driven by mathematical convenience and detached from institutional practice. Our central axiom formalizes a principle that Article~14 of China's 1997 railway pricing rules explicitly prescribes. The provision calls for degression with distance but leaves open how steeply the fare per kilometer should decline. Our characterization gives us a single parameter to measure the degree of degression. We estimate it from over two million published fares to compare tariffs under enterprise pricing and government regulation.

\subsection*{Related Literature}

The paper builds on the axiomatic study of cost sharing and fair allocation, from the Shapley and Aumann--Shapley values to serial cost-sharing methods \citep*{shapley1953value,aumann1974values,moulin1992serial,friedman1999three,sprumont1998ordinal}; \citet*{moulin2002axiomatic} and \citet*{hougaard2009introduction} survey this approach. We study a schedule of fares for overlapping trips. The shared segments link trip costs, and these links are central to the characterization. {\setcitestyle{yysep={,}}\citet*{young1987dividing,young1988distributive}} characterizes families of rules for allocating claims and tax burdens. In our setting, a single exponent indexes the distributional choices that remain once the three axioms are imposed.

A related mathematical problem arises in the characterization of contest success functions. \citet*{skaperdas1996contest} uses independence and common-scale invariance to obtain power impact functions. Our proof also leads to a multiplicative functional equation \citep*{aczel1966lectures}. The distinctive question here is whether overlapping trips, whose costs are sums of segment costs, permit enough independent comparisons to obtain the power form. The contrast between two-segment and longer lines answers this question.

Aumann--Shapley pricing gives the proportional member of our family an economic interpretation \citep*{billera1978internal,billera1982allocation,mirman1982demand,tauman1988aumann}. For an auxiliary linear production cost function with our segment costs as coefficients, the Aumann--Shapley price of a trip equals the sum of those costs. Its relative prices therefore coincide with the proportional power rule. Lower exponents introduce degression by reducing the relative burden per unit of cost on more costly trips.

Transport economics approaches fare design through efficiency, revenue requirements, and distributional objectives. \citet*{ramsey1927contribution}, \citet*{boiteux1956gestion}, and \citet*{baumol1970optimal} study how to meet revenue requirements while limiting efficiency losses. \citet*{diamond1975many} extends the Ramsey tax rule to heterogeneous consumers. Related work examines the choice between direct and indirect taxation \citep*{atkinson1976design} and how redistribution affects the marginal cost of public funds \citep*{sandmo1998mcpf}. Research on transport equity considers the burdens imposed by fare structures \citep*{taylor2009paying,bandegani2016evaluation,litman2022evaluating}. Our contribution is a formal foundation for the degree of degression and a way to compare it across observed tariffs, complementing analyses of the efficiency and welfare consequences of pricing.

Sections~\ref{sec:model}--\ref{sec:discussion} develop the model and characterizations. Section~\ref{sec:empirical-analysis} estimates the degree of degression in published fares, and Section~\ref{sec:conclusion} concludes. Proofs and supplementary empirical results appear in the appendix.

\section{Model}\label{sec:model}

Consider a railway line with $n\ge2$ consecutive segments connecting $n+1$ stations. We number the stations from $0$ at the origin to $n$ at the terminus, with $n-1$ intermediate stops. For $k=1,\ldots,n$, segment~$k$ connects stations $k-1$ and $k$ and has an assigned cost $c_k>0$. Let $\vc=(c_1,\ldots,c_n)\in\mathbb R_{++}^n$ denote the vector of segment costs. These costs are exogenous to the pricing problem. They may reflect operating, maintenance, and capital costs. Shared infrastructure costs are allocated to individual segments before the pricing rule is applied.

Write $\tripset=\{ij:0\le i<j\le n\}$ for the set of trips, or origin--destination (OD) pairs. A trip $ij$ from station $i$ to station $j$ traverses segments $i+1,\ldots,j$, so its assigned cost is $C_{ij}(\vc)=\sum_{k=i+1}^{j}c_k$. The full route, denoted by $0n$, covers all $n$ segments and has cost $C_{0n}(\vc)=\sum_{k=1}^{n}c_k$.

A \emph{pricing rule} is a function $p:\mathbb R_{++}^n\to\mathbb R_{++}^{\tripset}$. For each segment-cost vector $\vc$, it specifies a complete fare schedule, with $p_{ij}(\vc)$ denoting the fare for trip $ij$.

\section{Axioms}\label{sec:axioms}

The three axioms govern how fares compare across trips and respond to cost changes. Degressive Pricing requires the fare per unit cost to be weakly lower for more costly trips. Scale Consistency requires equal proportional cost changes to receive equal proportional fare adjustments. Fare Boundedness requires the fare for any part of the route to be no higher than that for the whole.

\begin{axiom}[Degressive Pricing, DP]\label{ax:dp}
For any $\vc \in \mathbb{R}_{++}^n$ and any $ij,kl\in \tripset$,
\begin{equation}
C_{ij}(\vc) \ge C_{kl}(\vc) \quad\Longrightarrow\quad
\frac{p_{ij}(\vc)}{C_{ij}(\vc)} \le \frac{p_{kl}(\vc)}{C_{kl}(\vc)}.
\end{equation}
\end{axiom}

DP has two fairness justifications. First, residents of remote areas must travel farther than residents of central areas to access centrally located services. This geographical disadvantage provides a reason to moderate the additional financial burden of longer trips. When cost is proportional to distance, DP addresses this concern by requiring that the fare per kilometer not increase with distance, consistent with the distance-degressive principle in the Ministry of Railways' \textit{Railway Passenger Transport Pricing Rules} \citep*{railway1997}. Second, DP implies \emph{equal treatment of equals}: trips with equal costs must have equal fares.

\begin{axiom}[Scale Consistency, SC]\label{ax:sc}
For any $\vc, \vc' \in \mathbb{R}_{++}^n$ and any $ij, kl \in  \tripset$,
\begin{equation}
\frac{C_{ij}(\vc')}{C_{ij}(\vc)} = \frac{C_{kl}(\vc')}{C_{kl}(\vc)}
\quad\Longrightarrow\quad
\frac{p_{ij}(\vc')}{p_{ij}(\vc)} = \frac{p_{kl}(\vc')}{p_{kl}(\vc)}.
\end{equation}
\end{axiom}

SC asks that proportional cost changes receive consistent treatment. Suppose the costs of two trips both double. Their fares should then change by the same factor. The common fare response need not match the proportional cost change and may depend on the wider cost environment.

\begin{axiom}[Fare Boundedness, FB]\label{ax:fb}
	For any $\vc\in\mathbb{R}_{++}^n$ and any $ij\in \tripset$, $p_{ij}(\vc) \le p_{0n}(\vc)$.
\end{axiom}

FB requires a passenger using part of the route to pay no more than a passenger using the entire route. The full-route fare thus provides a common upper bound, while its level remains unrestricted.

\section{Characterization}\label{sec:characterization}

Together, the three axioms yield a precise functional form. On a line with at least three segments, they characterize a one-parameter family of relative fare schedules. The pricing authority retains a choice over the degree of degression, expressed consistently throughout the fare schedule.

\begin{theorem}\label{thm:main}
Assume $n \ge 3$.
A pricing rule $p$ satisfies Degressive Pricing, Scale Consistency,
and Fare Boundedness
if and only if there exists an $\alpha \in [0,1]$ such that for all cost vectors $\vc\in\mathbb{R}_{++}^n$ and all trips $ij\in \tripset$,
\begin{equation}\label{eq:power}
\frac{p_{ij}(\vc)}{p_{0n}(\vc)} = r_{ij}(\vc)^\alpha \equiv \left(\frac{C_{ij}(\vc)}{C_{0n}(\vc)}\right)^{\alpha}.
\end{equation}
\end{theorem}

The parameter $\alpha$ determines the degree of degression. At $\alpha=1$, each trip pays in proportion to its assigned cost: a trip whose cost is half the full-route cost pays half the full-route fare. At $\alpha=0$, all trips have the same fare. Intermediate exponents allow fares to increase with trip cost, but less than proportionally. A lower $\alpha$ gives more costly trips a greater relative advantage in the rate they pay per unit cost.

The relative burden becomes clearer when fares are expressed per unit cost. For two trips with $C_{ij}(\vc)<C_{kl}(\vc)$, their relative unit-cost burdens satisfy
\begin{equation}
\frac{p_{ij}(\vc)/C_{ij}(\vc)}{p_{kl}(\vc)/C_{kl}(\vc)}
=\left[\frac{C_{ij}(\vc)}{C_{kl}(\vc)}\right]^{\alpha-1},
\end{equation}
which rises as $\alpha$ falls. The quantity $1-\alpha$ measures the degree of degression: it is zero under proportional charging and reaches one under equal fares. Greater degression places a larger relative burden per unit cost on less costly trips. When cost is proportional to distance, shorter trips thus bear a higher relative burden while longer trips receive more favorable relative charges.

To illustrate the degree of degression, hold the full-route fare at 100 and consider trips accounting for one-quarter and one-half of its cost. Proportionality gives fares of 25 and 50. With $\alpha=1/2$, they become 50 and approximately 70.7; with $\alpha=0$, both become 100. As degression increases, the fare ratio between the two trips moves closer to one even though their cost ratio is unchanged. At this fixed full-route fare, both sub-trip fares rise, with the less costly trip bearing the larger proportional increase.

The intuition for the characterization begins by comparing each trip with the full route. DP gives
\begin{equation}
\frac{p_{ij}(\vc)}{p_{0n}(\vc)}
\ge
\frac{C_{ij}(\vc)}{C_{0n}(\vc)}
\qquad\text{for every }\vc\in\mathbb{R}_{++}^n\text{ and }ij\in \tripset.
\end{equation}
A trip must therefore pay at least its cost-proportional share of the full-route fare. FB supplies the other bound: its relative fare cannot exceed one. SC links relative fares across cost environments. With at least three segments, the available cost comparisons restrict the choices between these bounds to a common power function.

The proof develops this argument in four steps. SC first makes each relative fare $p_{ij}(\vc)/p_{0n}(\vc)$ depend on the cost vector through the trip's cost share $C_{ij}(\vc)/C_{0n}(\vc)$; write the resulting function as $g_{ij}$. Comparing equal proportional changes from different initial shares then yields a multiplicative Cauchy equation. The fare bounds provide the regularity needed to solve it, giving $g_{ij}(r)=a_{ij}r^\alpha$ with a common exponent and positive trip-specific coefficients. The last two steps use the same bounds to restrict the exponent to $[0,1]$ and eliminate the coefficients, so that $a_{ij}=1$ for every trip. The power form thus follows from the pricing principles themselves, without a separate continuity assumption. Appendix~\ref{app:proof-thm1} gives the complete proof.

\begin{remark}[Independence of the Axioms]\label{rem:independence}
	Each axiom in Theorem~\ref{thm:main} is essential. Removing any one admits rules outside the characterized family.

	Dropping DP: Take $p_{ij}(\vc) = p_{0n}(\vc)\,r_{ij}^\alpha$ with $\alpha > 1$, e.g., $\alpha = 2$.
	SC follows from the sufficiency argument in Theorem~\ref{thm:main}.
	FB holds since $r_{ij}^\alpha \le 1$ for $\alpha > 0$.
	DP fails since $p_{ij}(\vc)/C_{ij}(\vc) \propto r_{ij}^{\alpha-1}$, which is strictly increasing in $r_{ij}$ when $\alpha > 1$.

	Dropping SC: Define $g(r) = r(2-r)$ and set $p_{ij}(\vc) = p_{0n}(\vc)\,g(r_{ij}(\vc))$.
	Since $g(r)/r = 2-r$ is strictly decreasing in $r$, DP holds.
	FB holds because $g(r) \le 1$.
	SC fails since, with $r = 1/3$, $s = 1/2$, $\lambda = 3/2$, we have $g(\lambda r)/g(r) = 27/20 \neq 5/4 = g(\lambda s)/g(s)$.
	These shares are feasible for the nested trips $01$ and $02$: when $n=3$, take $\vc=(1/3,1/6,1/2)$ and $\vc'=(1/2,1/4,1/4)$, both with total cost one. When $n>3$, distribute the respective residual costs $1/2$ and $1/4$ equally among segments $3,\ldots,n$. The costs of both trips then increase by a factor of $3/2$, whereas their relative-fare multipliers differ as displayed.

	Dropping FB: Take $p_{ij}(\vc) = p_{0n}(\vc)\,r_{ij}^\alpha$ with $\alpha < 0$, e.g., $\alpha = -1$.
	The verification in Theorem~\ref{thm:main} establishes SC and DP.
	FB fails since $p_{ij}/p_{0n} = r_{ij}^\alpha > 1$ for any $r_{ij} \in (0,1)$.
\end{remark}

At least three segments are essential to this conclusion. The example below illustrates that, on a two-segment line, there are rules outside the power family satisfying the aforementioned axioms.

\begin{example}
	\label{eg:n2}
	Assume $n=2$.
	Let $g(r)=r(2-r)$ for $0<r\le1$. For arbitrary $\vc\in\mathbb{R}_{++}^2$, define $p_{02}(\vc)=1$ and
	\begin{equation}
	p_{01}(\vc)=g\!\left(\frac{C_{01}(\vc)}{C_{02}(\vc)}\right),
	\qquad
	p_{12}(\vc)=g\!\left(\frac{C_{12}(\vc)}{C_{02}(\vc)}\right).
	\end{equation}

	This pricing rule satisfies DP, SC, and FB but is not a member of the common power family. To verify FB, note that $g(r)=1-(1-r)^2\in(0,1]$ for $0<r\le1$. Since $g(1)=1$, the same formula applies to all three trips, including the full route, and
	\begin{equation}
	\frac{p_{ij}(\vc)}{C_{ij}(\vc)}
	=\frac{2-C_{ij}(\vc)/C_{02}(\vc)}{C_{02}(\vc)}.
	\end{equation}
	This expression decreases with trip cost at a fixed $\vc$, establishing DP.
	For SC, equal proportional changes in the costs of any two distinct trips imply $\vc'=\lambda \vc$ for some $\lambda>0$: any two of $c_1$, $c_2$, and $c_1+c_2$ determine both segment costs. Common scaling leaves all cost shares, and hence all fares, unchanged. The comparison of a trip with itself is immediate.
	Finally, a power function would satisfy $g(1/4)=g(1/2)^2$, but here $g(1/4)=7/16\ne9/16=g(1/2)^2$. Thus no power exponent represents this rule.
\end{example}

The source of this freedom is that the two sub-trip shares obey $r_{01}(\vc)+r_{12}(\vc)=1$. Equal proportional cost changes for any two distinct trips imply $\vc'=\lambda \vc$ for some $\lambda>0$, leaving both shares unchanged. SC then preserves relative fares under common rescaling but cannot connect their responses at different shares. A third segment makes further comparisons possible: costs on the rest of the line can adjust while two trip costs change by the same proportion and the full-route cost stays fixed. This is why the rule in Example~\ref{eg:n2} is admissible on two segments but violates SC on longer lines.

DP and FB still bound each sub-trip fare between its cost-proportional share of the full-route fare and the full-route fare itself. They also require the more costly sub-trip to carry no higher fare per unit cost. The next theorem describes the freedom remaining under these restrictions.

\begin{theorem}\label{thm:n2}
Assume $n=2$.
A pricing rule $p$ satisfies Degressive Pricing, Scale Consistency, and Fare Boundedness if and only if there exist functions $f_1,f_2:(0,1)\to(0,1]$ such that for all $\vc\in\mathbb{R}_{++}^2$,
\begin{equation}
\frac{p_{01}(\vc)}{p_{02}(\vc)} = f_1\!\left(\frac{C_{01}(\vc)}{C_{02}(\vc)}\right), \qquad
\frac{p_{12}(\vc)}{p_{02}(\vc)} = f_2\!\left(\frac{C_{12}(\vc)}{C_{02}(\vc)}\right),
\end{equation}
and $f_1,f_2$ satisfy, for all $x\in(0,1)$:
\begin{enumerate}[label=(\roman*),nosep]
    \item $x \le f_i(x) \le 1$ for $i=1,2$;
    \item $\frac{f_1(x)}{x} \le \frac{f_2(1-x)}{1-x}$ for all $x \ge 1/2$, and $\frac{f_1(x)}{x} \ge \frac{f_2(1-x)}{1-x}$ for all $x \le 1/2$.
\end{enumerate}
\end{theorem}

The functions $f_1$ and $f_2$ allow the two sub-trip fares to respond differently to their respective cost shares, subject to the bounds and ordering stated in the theorem. SC makes this cost-share representation possible: applying it to $(01,02)$ and $(12,02)$ eliminates dependence on the overall cost scale. DP and FB then give condition~(i), while DP between the two sub-trips gives condition~(ii). Conversely, any pair of functions with these properties satisfies the three axioms. Appendix~\ref{app:proof-thm2} provides the proof.

\section{Further Theoretical Results}\label{sec:discussion}

This section decomposes Scale Consistency into two axioms to obtain an alternative characterization of the power family, then relates its proportional member to Aumann--Shapley pricing.

\subsection{An Alternative Characterization}\label{sec:alt-char}

SC combines two judgments about which cost changes matter for relative fares. First, a common scaling of all segment costs leaves relative trip costs unchanged. Second, other changes may leave the costs of two particular trips unchanged. The following axioms require relative fares to remain unchanged in these two cases.

\begin{axiom}[Relative Scale Invariance, RSI]\label{ax:rsi}
For any $\vc\in\mathbb{R}_{++}^n$, any $\lambda>0$, and any $ij\in \tripset$,
\begin{equation}
\frac{p_{ij}(\lambda \vc)}{p_{0n}(\lambda \vc)}
=
\frac{p_{ij}(\vc)}{p_{0n}(\vc)}.
\end{equation}
\end{axiom}

When all assigned costs rise by the same percentage, each trip retains its share of the full-route cost. RSI requires it to retain the same share of the full-route fare. The authority may adjust the overall charge, but a common cost scaling should not change relative charges across trips.

\begin{axiom}[Independence of Irrelevant Costs, IIC]\label{ax:iic}
For any $\vc,\vc'\in\mathbb{R}_{++}^n$ and any $ij,kl\in \tripset$,
\begin{equation}
\left.
\begin{aligned}
C_{ij}(\vc')&=C_{ij}(\vc),\\
C_{kl}(\vc')&=C_{kl}(\vc)
\end{aligned}
\right\}
\quad\Longrightarrow\quad
\frac{p_{ij}(\vc')}{p_{kl}(\vc')}
=
\frac{p_{ij}(\vc)}{p_{kl}(\vc)}.
\end{equation}
\end{axiom}

IIC bases the comparison of two fares on the costs of the corresponding trips. When both costs remain unchanged, their fare ratio should remain unchanged as well. For example, higher costs on a segment used by neither trip may lead the authority to raise both fares, but they provide no reason to shift the relative burden between these passengers. The same reasoning applies to reallocations within the trips that leave both total costs intact.

Together, these two requirements are equivalent to Scale Consistency.

\begin{lemma}\label{lem:decompose}
For any $n\ge2$, a pricing rule satisfies Scale Consistency if and only if it satisfies both Relative Scale Invariance and Independence of Irrelevant Costs.
\end{lemma}

The proof appears in Appendix~\ref{app:proof-decomp}. Combining the decomposition with Theorem~\ref{thm:main} gives an alternative characterization of the power family.

\begin{theorem}\label{thm:alt}
Assume $n\ge3$.
A pricing rule $p$ satisfies Degressive Pricing, Fare Boundedness, Relative Scale Invariance, and Independence of Irrelevant Costs if and only if there exists an $\alpha\in[0,1]$ such that, for all $\vc\in\mathbb{R}_{++}^n$ and all $ij\in \tripset$,
\begin{equation}\label{eq:power-alt}
\frac{p_{ij}(\vc)}{p_{0n}(\vc)}
=
\left(\frac{C_{ij}(\vc)}{C_{0n}(\vc)}\right)^\alpha.
\end{equation}
\end{theorem}

Dropping any one of the axioms in Theorem~\ref{thm:alt} admits pricing rules outside the characterized power family. The detailed verification is provided in Appendix~\ref{app:proof-indep-components}.

The decomposition of SC in Lemma~\ref{lem:decompose} gives the two-segment exception a more tangible explanation. Specifically, fixing the costs of any two distinct trips fixes both segment costs, so IIC adds no restriction and SC reduces to RSI. With more segments, IIC also links relative fares across distinct cost vectors that preserve the two trip costs.

\subsection{Aumann--Shapley Pricing}\label{sec:shapley}

The proportional endpoint has a connection to Aumann--Shapley (AS) pricing. This approach allocates production costs by averaging marginal costs along a common expansion path \citep*{aumann1974values, billera1982allocation, tauman1988aumann}. For a continuously differentiable, non-decreasing cost function $\mathcal C:\mathbb R_+^m\to\mathbb R_+$ with $\mathcal C(0)=0$, the AS unit price of good $i$ at $\vQ=(q_1,\ldots,q_m)$ is
\begin{equation}
a_i(\mathcal C,\vQ)=\int_0^1\frac{\partial\mathcal C}{\partial q_i}(t\vQ)\,dt.
\end{equation}
The integral follows production from zero to $\vQ$, expanding all quantities in the same proportion. The cost allocated to good~$i$ is $q_i a_i(\mathcal C,\vQ)$, and these allocations sum to $\mathcal C(\vQ)$.

To see the connection, regard a trip as a bundle of the segments it uses. Fix $\vc\in\mathbb R_{++}^n$ and construct an auxiliary linear cost function that treats the assigned segment costs as constant unit costs:
\begin{equation}
\mathcal C_\vc(\vQ)=\sum_{k=1}^n c_kq_k,
\end{equation}
where $q_k$ denotes usage of segment~$k$. Marginal costs are constant in this linear benchmark, so averaging them along the expansion path leaves $a_k(\mathcal C_\vc,\vQ)=c_k$ for every $\vQ$. A trip from $i$ to $j$ uses one unit of each segment $i+1,\ldots,j$, and therefore has AS bundle price
\begin{equation}
b^{\mathrm{AS}}_{ij}(\vc):=\sum_{k=i+1}^j a_k(\mathcal C_\vc,\vQ)=C_{ij}(\vc).
\end{equation}
Comparing that price with the full-route bundle price gives
\begin{equation}
\frac{b^{\mathrm{AS}}_{ij}(\vc)}{b^{\mathrm{AS}}_{0n}(\vc)}
=\frac{C_{ij}(\vc)}{C_{0n}(\vc)}=r_{ij}(\vc),
\end{equation}
precisely the relative fare schedule at $\alpha=1$. Fares at this endpoint can thus be written as
\begin{equation}
p_{ij}(\vc)=\frac{p_{0n}(\vc)}{C_{0n}(\vc)}\,b^{\mathrm{AS}}_{ij}(\vc).
\end{equation}
Choosing $p_{0n}(\vc)=C_{0n}(\vc)$ reproduces the AS bundle prices in levels; another positive full-route fare rescales them by a common factor. Thus, for this auxiliary linear technology, AS pricing gives the proportional endpoint of the power family. Degressive members of the family give more costly trips a lower relative rate per unit cost, while retaining the consistency and boundedness requirements.

\section{Empirical Analysis}\label{sec:empirical-analysis}
\begingroup\widowpenalty=10000\clubpenalty=10000

The power rule characterized by Theorem~\ref{thm:main} provides a normative benchmark for fare design and a measure of degression in observed tariffs. We apply it to China's published railway fares to compare how charges vary across service categories and products. With distances as proxies for trip costs, we first assess how closely the power form describes the observed fare schedules, then examine their estimated degrees of degression in light of pricing institutions and service roles. Comparisons within a common route-length range and on services offering both seats and sleepers show how the findings depend on the services represented in each sample. As a robustness check, we replace distance with travel time as the proxy for trip cost.

\subsection{Institutional Background}\label{sec:institutions}

China's railway pricing combines enterprise pricing for high-speed services with government regulation of basic conventional products.

Effective on January 1, 2016, the National Development and Reform Commission (NDRC) delegated pricing authority for first- and second-class seats on multiple-unit services to railway transport enterprises, while retaining regulatory oversight \citep*{ndrc2015}. The policy covers services with design speeds of at least 200 km/h on railways wholly owned or controlled by centrally managed enterprises. Business class, superior class, and multiple-unit sleeping accommodation were already subject to market pricing. Under enterprise pricing, operators consider construction and operating costs, demand, and competition when setting or revising fares \citep*{ndrc2021pricing}.

On railways wholly owned or controlled by centrally managed enterprises, conventional hard-seat and hard-sleeper fares remain subject to government regulation. The NDRC associates these products with basic travel needs and a public-service role \citep*{ndrc2021pricing}. Pricing authority for soft seats and soft sleepers on centrally owned or controlled railways was delegated to railway enterprises in June 2016, with published fares and discounted selling prices \citep*{ndrc2016}. These institutional distinctions motivate our benchmark comparison of high-speed second class and conventional hard seats.

Distance and accommodation class have long been explicit inputs into published fare schedules. The 2007 multiple-unit pricing notice calculated specified first- and second-class fares from prescribed per-kilometer rates and tariff mileage \citep*{railway2007mu}. This proportional pricing structure predates the delegation of pricing authority that took effect in 2016. Article~14 of the 1997 pricing rules established distance degression as a general principle, subject to separate provisions for particular services \citep*{railway1997}. These provisions provide institutional context for comparing the degree of degression across service categories and products.

For enterprise-priced products, the pricing framework distinguishes two price concepts. A \textbf{published fare} is the operator's undiscounted fare for a trip and product, publicly posted on the 12306 platform. The \textbf{actual selling price} is the amount paid by the passenger, which the operator may discount below the published fare in response to market conditions and passenger demand. Under the 2015 notice, changes to published fares must be announced at least 30 days in advance \citep*{ndrc2015}. We use published fares to study how the schedule treats trips of different lengths separately from these discounts. Estimating $\alpha$ summarizes this aspect of the schedule in a comparable measure of degression.

\subsection{Data}\label{sec:data-new}

We obtain timetables and published fares from China's official 12306 platform \citep*{rail12306data2026}. A \emph{service} is identified by its public service numbers, direction, and scheduled stops. A \emph{trip} connects an origin and destination along that service's route; a \emph{dated service} is identified by the service and its origin date, the date of departure from the first station. We first combine several daily train directories to identify candidate services, then retrieve their scheduled stops and the fares between origin and destination stations along each route. Published fares are available for 11,567 of the 12,965 candidate services (89.2\%). Each seat class and each combination of sleeper class and berth position is treated as a separate product. Each observation is a positive fare for a specified service, origin date, origin--destination (OD) pair, and product. The collected raw data contain 2,163,537 such observations on 662,916 dated service--OD pairs.

The target origin date is October 27, 2026, an arbitrary weekday, which accounts for 94.6\% of the collected fares. The remaining observations come from October 24--26 and 28--30, supplementing services for which no fare was obtained on the target date, mainly services that do not operate daily. Appendix~\ref{sec:sources-dates-mileage} reports the date composition and additional details on sample construction.

We obtain trip distances by matching each service's complete scheduled stop sequence in 12306 to Lulutong \citep*{lulutong2026}. We retain fares with compatible, positive distances and do not impute missing mileage, leaving 2,041,032 observations out of 2,163,537 raw observations.

Finally, we retain services with at least four scheduled stops, including the origin and terminus ($n\ge3$). In addition, for each service and product, fares must cover at least two different trip distances to identify the fare--distance relationship. The resulting estimation sample contains 2,032,961 fares on 604,487 dated service--OD pairs across 9,381 services. Table~\ref{tab:national-coverage} reports service counts at each stage, with the corresponding fare counts in parentheses.

\begin{table}[!htbp]\centering\footnotesize\singlespacing
\caption{Service and Fare Coverage across Sample Construction Stages}\label{tab:national-coverage}
\begin{tabular}{lrrrr}\toprule
\colheading{Category} & \colheading{Candidates} & \colheading{With fares} & \colheading{Mileage matched} & \colheading{Estimation sample} \\\midrule
G & 4,872 & 4,342 & 4,245 & 3,800 \\
 & {\footnotesize ---} & {\footnotesize (844,274)} & {\footnotesize (822,111)} & {\footnotesize (819,367)} \\
D & 2,720 & 2,482 & 2,396 & 2,046 \\
 & {\footnotesize ---} & {\footnotesize (280,980)} & {\footnotesize (276,319)} & {\footnotesize (274,416)} \\
C & 2,747 & 2,518 & 2,255 & 1,716 \\
 & {\footnotesize ---} & {\footnotesize (133,028)} & {\footnotesize (90,105)} & {\footnotesize (87,480)} \\
T & 131 & 108 & 108 & 102 \\
 & {\footnotesize ---} & {\footnotesize (78,496)} & {\footnotesize (77,128)} & {\footnotesize (77,092)} \\
Z & 184 & 150 & 143 & 136 \\
 & {\footnotesize ---} & {\footnotesize (115,964)} & {\footnotesize (107,041)} & {\footnotesize (107,013)} \\
K & 952 & 863 & 834 & 789 \\
 & {\footnotesize ---} & {\footnotesize (674,568)} & {\footnotesize (634,937)} & {\footnotesize (634,736)} \\
Numeric & 240 & 225 & 217 & 198 \\
 & {\footnotesize ---} & {\footnotesize (13,817)} & {\footnotesize (13,547)} & {\footnotesize (13,511)} \\
S & 954 & 857 & 773 & 586 \\
 & {\footnotesize ---} & {\footnotesize (20,410)} & {\footnotesize (18,024)} & {\footnotesize (17,545)} \\
Y & 165 & 22 & 13 & 8 \\
 & {\footnotesize ---} & {\footnotesize (2,000)} & {\footnotesize (1,820)} & {\footnotesize (1,801)} \\
\midrule
Total & 12,965 & 11,567 & 10,984 & 9,381 \\
 & {\footnotesize ---} & {\footnotesize (2,163,537)} & {\footnotesize (2,041,032)} & {\footnotesize (2,032,961)} \\
\bottomrule\end{tabular}
\begin{minipage}{\textwidth}\footnotesize\textit{Notes:} Each cell reports distinct services, with fare observations in parentheses below. A fare observation is a positive published fare for a product on a dated service--OD pair. Dashes indicate that fares have not yet been counted at the candidate-list stage.\end{minipage}
\end{table}

\FloatBarrier
\subsection{Empirical Model}\label{sec:estimand-new}

For a service $t$ with $n$ segments and a product $s$, the normalized rule is
\begin{equation}\label{eq:empirical-cost-rule}
\frac{p_{ij,ts}}{p_{0n,ts}}
=\left(\frac{C_{ij,ts}}{C_{0n,ts}}\right)^{\alpha_{ts}}.
\end{equation}
Distance provides an observable approximation to trip cost. If $c_{k,ts}=\kappa_{ts}d_{k-1,k,t}$ with $\kappa_{ts}>0$, cost shares equal distance shares even when cost per kilometer differs across services and accommodation classes. Taking logarithms then motivates the estimating equation
\begin{equation}\label{eq:empirical-fe}
\log p_{ij,ts}=b_{ts}+\alpha_s\log d_{ij,t}+\varepsilon_{ij,ts}.
\end{equation}
The distance $d_{ij,t}$ has no product index $s$ because all products on service $t$ cover the same distance between stations $i$ and $j$. The service--product intercept $b_{ts}$ absorbs the overall fare level and route length. We estimate it with the common slope identified by variation in fares and distances across trips within services.

We estimate \eqref{eq:empirical-fe} separately for each product and comparison group by unconstrained OLS with service fixed effects. The pooled coefficient summarizes the within-service fare--distance relationships in the selected sample. Standard errors are clustered by service and unordered station pair \citep*{cameron2011multiway}.

\subsection{Results}

We begin with the benchmark seat products to compare degression across institutional settings and service categories. We then examine whether the category differences persist within a common range of route lengths and how degression varies across services with different numbers of segments. Finally, we compare product classes and examine whether the seat--sleeper differences persist on services offering both products.

\subsubsection{Benchmark Estimates by Service Category}\label{sec:basic-seat-comparison}

Table~\ref{tab:basic-seat-groups} reports estimates for the benchmark seat products: second class on high-speed services, with G/D/C prefixes, and hard seats on conventional services, with T/Z/K prefixes or purely numeric service numbers. It also reports each category separately, including S suburban and Y tourist services \citep*{chinarailway2023}.

\begin{table}[htbp]\centering\setlength{\tabcolsep}{4pt}\footnotesize\singlespacing
\caption{Benchmark Seat Estimates by Service Group}\label{tab:basic-seat-groups}
\begin{tabular}{llrrrrr}\toprule
\colheading{Group} & \colheading{Product} & \colheading{Fares} & \colheading{Services} & \colheading{$\hat\alpha$} & \colheading{95\% confidence interval} & \colheading{Within $R^2$} \\
\midrule
G/D/C & Second class & 440,441 & 7,560 & 0.980 & [0.975, 0.984] & 0.981 \\
T/Z/K + numeric & Hard seat & 145,867 & 1,184 & 0.829 & [0.825, 0.834] & 0.986 \\
\midrule
G & Second class & 272,269 & 3,800 & 0.993 & [0.988, 0.997] & 0.983 \\
D & Second class & 120,712 & 2,044 & 0.984 & [0.979, 0.989] & 0.988 \\
C & Second class & 47,460 & 1,716 & 0.878 & [0.859, 0.898] & 0.948 \\
T & Hard seat & 13,041 & 96 & 0.837 & [0.830, 0.844] & 0.991 \\
Z & Hard seat & 16,134 & 112 & 0.835 & [0.826, 0.844] & 0.991 \\
K & Hard seat & 109,783 & 778 & 0.832 & [0.827, 0.837] & 0.988 \\
Numeric & Hard seat & 6,909 & 198 & 0.733 & [0.706, 0.760] & 0.926 \\
S & Second class & 16,827 & 577 & 0.644 & [0.580, 0.708] & 0.850 \\
S & Hard seat & 84 & 9 & 0.346 & [0.290, 0.401] & 0.917 \\
Y & Hard seat & 269 & 6 & 0.789 & [0.722, 0.855] & 0.955 \\
\bottomrule\end{tabular}
\begin{minipage}{\textwidth}\footnotesize\textit{Notes:} Each row pools fares for the indicated group and product, with a common distance coefficient and a separate intercept for each service. Within $R^2$ measures the share of variation in log fares within services explained by log distance.\end{minipage}
\end{table}

The main contrast is between nearly proportional high-speed fares and more degressive conventional fares. The pooled exponents are 0.980 and 0.829, respectively, with within-service $R^2$ values of 0.981 and 0.986. Thus the power form fits both groups closely, but describes different degrees of degression. Doubling distance raises the fitted fare by about 97\% for high-speed second class and 78\% for conventional hard seats, reducing the price per kilometer by about 1.4\% and 11.2\%. Conventional hard seats give longer trips a substantially greater unit-price advantage.

The contrast is consistent with differences in the pricing structures and institutional roles of the two products. Near-proportional multiple-unit fares have a precedent in the 2007 notice, which prescribed per-kilometer rates for specified first- and second-class products \citep*{railway2007mu}. The 2016 reform subsequently gave enterprises greater discretion over these fares \citep*{ndrc2015}. Conventional hard seats, by contrast, remain regulated, and the NDRC explicitly associates hard seats and hard sleepers with the basic travel needs of lower- and middle-income passengers and a public-service role \citep*{ndrc2021pricing}. Their stronger distance degression accords with this role by giving passengers who travel farther a larger reduction in fares per kilometer.

Within the high-speed group, G and D second-class exponents are close to one, at 0.993 and 0.984, whereas C has a lower exponent of 0.878. The categories also have different service roles: G denotes high-speed MU services, D other MU services, and C intercity services connecting neighboring cities or urban regions \citep*{chinarailway2023,chinarailway2024codes}. C services have generally shorter routes in our sample. Their regional role and shorter routes provide a possible explanation for their different fare--distance pattern.

Among conventional services, T, Z, and K denote express, direct express, and fast services, while numeric codes identify ordinary passenger services \citep*{chinarailway2023}. Despite these different designations, the T, Z, and K hard-seat exponents are very similar: 0.837, 0.835, and 0.832. This similarity is consistent with a shared regulated tariff framework across different service classes. Numeric-code services have a lower exponent, 0.733, and a within-service $R^2$ of 0.926. Numeric-code services also have generally shorter routes in this sample.

The specialized S and Y categories exhibit further variation. The S estimates are 0.644 for second class and 0.346 for hard seats. The hard-seat estimate uses only 84 fares on nine services. Seventy observations come from six Beijing suburban services, with fares of 3--8 yuan over distances of 5--72 km. The suburban designation distinguishes these services from the intercity C category; the low fares and strong degression in this small hard-seat sample are consistent with a local public-transport role. Y hard seats have an exponent of 0.789, based on 269 fares on six services. Given their specialized suburban and tourist roles, S and Y are excluded from the subsequent route-length, segment-count, and product-class comparisons.

\subsubsection{Comparison by Route Length}\label{sec:category-distance}

As noted above, route lengths differ systematically across service categories. We therefore investigate whether differences in the degree of degression persist within a common range of route lengths.

Route length is the distance from a service's first to its last scheduled station. Consistent full-route mileage is available for 8,669 of the 8,744 services in the two benchmark groups. Table~\ref{tab:route-length-summary} summarizes the route-length distributions.

\begin{table}[htbp]\centering\footnotesize\singlespacing
\caption{Route Lengths by Service Category (km)}\label{tab:route-length-summary}
\begin{tabular}{lrrrrr}\toprule
\colheading{Category} & \colheading{Services} & \colheading{Range} & \colheading{25th percentile} & \colheading{Median} & \colheading{75th percentile} \\\midrule
G & 3,769 & 65--2,760 & 460 & 860 & 1,291 \\
D & 2,027 & 69--3,144 & 343 & 595 & 1,005 \\
C & 1,706 & 24--1,154 & 149 & 251 & 378 \\
T & 95 & 179--4,051 & 1,009 & 1,602 & 2,327 \\
Z & 110 & 206--4,974 & 1,971 & 2,554.5 & 3,308 \\
K & 765 & 108--4,086 & 586 & 1,135 & 1,922 \\
Numeric & 197 & 40--1,706 & 165 & 252 & 381 \\
\bottomrule\end{tabular}
\end{table}
\FloatBarrier

The medians and quartiles show that C and numeric-code services are concentrated on shorter routes, while T and Z services generally cover much longer routes. The intersection of all seven categories' ranges is 206--1,154 km. We select services with route lengths in this interval and re-estimate the model.

\begin{table}[htbp]\centering\footnotesize\singlespacing
\caption{Benchmark Seat Estimates within a Common Route-Length Range}\label{tab:common-distance-support}
\begin{tabular}{lrrrrr}\toprule
 & \colheading{Full sample} & \multicolumn{4}{c}{Selected services: route length 206--1,154 km} \\
\cmidrule(lr){3-6}
\colheading{Group} & \colheading{$\hat\alpha$} & \colheading{$\hat\alpha$} & \colheading{95\% confidence interval} & \colheading{Fares} & \colheading{Services} \\\midrule
G/D/C & 0.980 & 0.979 & [0.974, 0.984] & 181,739 & 4,657 \\
T/Z/K + numeric & 0.829 & 0.779 & [0.769, 0.790] & 24,268 & 521 \\
\midrule
G & 0.993 & 0.987 & [0.981, 0.993] & 98,977 & 2,300 \\
D & 0.984 & 0.979 & [0.973, 0.986] & 57,813 & 1,388 \\
C & 0.878 & 0.944 & [0.925, 0.963] & 24,949 & 969 \\
T & 0.837 & 0.783 & [0.755, 0.811] & 1,133 & 24 \\
Z & 0.835 & 0.738 & [0.643, 0.833] & 314 & 14 \\
K & 0.832 & 0.792 & [0.782, 0.803] & 17,379 & 362 \\
Numeric & 0.733 & 0.737 & [0.711, 0.762] & 5,442 & 121 \\
\bottomrule\end{tabular}
\begin{minipage}{\textwidth}\footnotesize\textit{Notes:} G/D/C uses second class; T/Z/K and numeric services use hard seats.\end{minipage}
\end{table}

Table~\ref{tab:common-distance-support} shows that C's exponent rises from 0.878 to 0.944, while G and D move from 0.993 and 0.984 to 0.987 and 0.979. The C--G/D gap is consequently smaller among services in the common route-length range, although C still has the lower estimate.

The T, Z, and K exponents fall to 0.783, 0.738, and 0.792, while the numeric-code estimate remains close to its full-sample value, at 0.737. The Z result is less precise because only 14 services remain. The pooled conventional exponent falls to 0.779, whereas high-speed second class remains nearly proportional at 0.979. The difference between the two benchmark groups therefore increases from about 0.15 to 0.20. Restricting route lengths narrows the C--G/D contrast while preserving, and in this sample widening, the high-speed--conventional contrast. These different responses show which comparisons are sensitive to the selection of services; the stronger degression of conventional hard seats is present in both samples.
\FloatBarrier

\subsubsection{Comparison by Number of Segments}\label{sec:aggregation-support}

Having examined route length, we next consider another feature of service structure: the number of scheduled segments, $n$. We compare high-speed second class and conventional hard seats across services with different segment counts. Figure~\ref{fig:alpha-by-n} plots the estimated exponents against segment counts.

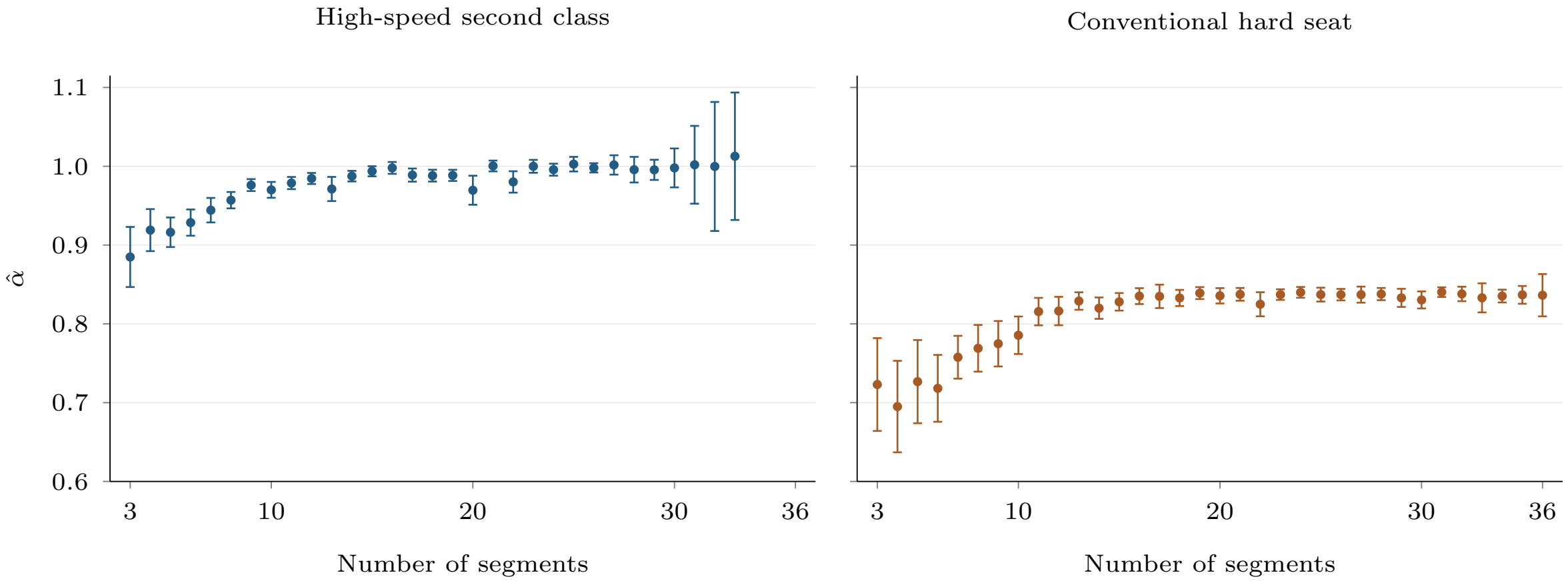
\begin{figure}[htbp]\centering
\begin{tikzpicture}
\definecolor{railHighSpeed}{HTML}{225B83}
\definecolor{railConventional}{HTML}{A85A24}
\begin{groupplot}[
  group style={group size=2 by 1,horizontal sep=.025\textwidth},
  scale only axis, width=.424\textwidth, height=.244\textwidth,
  /tikz/font=\fontsize{7}{8.4}\selectfont,
  title style={font=\fontsize{7}{8.4}\selectfont,yshift=3pt},
  label style={font=\fontsize{7}{8.4}\selectfont},
  tick label style={font=\fontsize{7}{8.4}\selectfont},
  xmin=2, xmax=37, ymin=.60, ymax=1.115,
  xtick={3,10,20,30,36}, ytick={.6,.7,.8,.9,1.0,1.1},
  yticklabel style={/pgf/number format/fixed,/pgf/number format/precision=1,/pgf/number format/fixed zerofill},
  axis x line*=bottom, axis y line*=left,
  axis line style={line width=.35pt},
  tick align=outside, tick style={line width=.35pt},
  major tick length=2pt, minor tick num=0,
  ymajorgrids=true, xmajorgrids=false, grid style={draw=black!10,line width=.25pt},
  xlabel={Number of segments}, xlabel style={yshift=-2pt},
  clip=true, clip mode=individual,
  scaled ticks=false
]
\nextgroupplot[title={High-speed second class},ylabel={$\hat{\alpha}$}]
\addplot+[
  only marks, mark=*, mark size=1.1pt, color=railHighSpeed,
  mark options={solid},
  error bars/.cd, y dir=both, y explicit,
  error bar style={line width=.5pt},
  error mark options={rotate=90,mark size=1.25pt,line width=.5pt}
] table[row sep=\\,x=segments,y=alpha,y error minus=error_minus,y error plus=error_plus] {
    segments alpha ci_low ci_high error_minus error_plus \\
    3 0.88486714935153232 0.84672535907304469 0.92300893963001995 0.038141790278487631 0.038141790278487631 \\
    4 0.91898164718894804 0.89229683694043405 0.94566645743746203 0.02668481024851399 0.02668481024851399 \\
    5 0.91624924983751521 0.89748303338063995 0.93501546629439047 0.018766216456875262 0.018766216456875262 \\
    6 0.92851927673422041 0.91185448751077935 0.94518406595766147 0.016664789223441057 0.016664789223441057 \\
    7 0.94427703878751945 0.92872717780356329 0.95982689977147562 0.015549860983956165 0.015549860983956165 \\
    8 0.95697712868580898 0.94656175429223854 0.96739250307937941 0.010415374393570431 0.010415374393570431 \\
    9 0.97610905829571815 0.96851442773662522 0.98370368885481108 0.0075946305590929297 0.0075946305590929297 \\
    10 0.97006205045498084 0.95999002738421868 0.980134073525743 0.010072023070762159 0.010072023070762159 \\
    11 0.97871743372276521 0.97098499417861561 0.9864498732669148 0.0077324395441495941 0.0077324395441495941 \\
    12 0.98452389641359772 0.97750186753666657 0.99154592529052887 0.0070220288769311523 0.0070220288769311523 \\
    13 0.9711687374457717 0.95581746960225689 0.98652000528928652 0.015351267843514815 0.015351267843514815 \\
    14 0.98747392789481925 0.98072299076954983 0.99422486502008867 0.0067509371252694184 0.0067509371252694184 \\
    15 0.99365225253543354 0.98723887334272098 1.000065631728146 0.006413379192712565 0.0064133791927124539 \\
    16 0.9979239836230025 0.99039691733929114 1.005451049906714 0.0075270662837113589 0.0075270662837114699 \\
    17 0.98884349256489035 0.98050980636041785 0.99717717876936285 0.0083336862044725013 0.0083336862044725013 \\
    18 0.98809846831057002 0.98061514312308029 0.99558179349805975 0.0074833251874897311 0.0074833251874897311 \\
    19 0.98842827366388941 0.98133169245432184 0.99552485487345699 0.0070965812095675762 0.0070965812095675762 \\
    20 0.96957865528600595 0.95113858780020488 0.98801872277180702 0.01844006748580107 0.01844006748580107 \\
    21 1.0003850255331967 0.99352698912890391 1.0072430619374897 0.0068580364042928332 0.0068580364042929443 \\
    22 0.9801358442425957 0.9665563809515938 0.9937153075335976 0.013579463291001903 0.013579463291001903 \\
    23 0.99993979263239641 0.99172424469130793 1.0081553405734849 0.0082155479410884746 0.0082155479410884746 \\
    24 0.9956682657909639 0.98805296252310526 1.0032835690588227 0.0076153032678586419 0.0076153032678587529 \\
    25 1.0027107162233244 0.99345029887726077 1.0119711335693879 0.009260417346063643 0.009260417346063532 \\
    26 0.99801189981476246 0.99209511379537174 1.0039286858341532 0.0059167860193907185 0.0059167860193907185 \\
    27 1.0016820162939306 0.98939342821880449 1.0139706043690568 0.012288588075126117 0.012288588075126228 \\
    28 0.99568393785089082 0.97942859658902126 1.0119392791127604 0.01625534126186956 0.01625534126186956 \\
    29 0.99547860770778596 0.98266976449169341 1.0082874509238784 0.012808843216092547 0.012808843216092436 \\
    30 0.99793760216433969 0.97324690586598994 1.0226282984626893 0.024690696298349746 0.024690696298349635 \\
    31 1.0018977942576377 0.95252513867003774 1.0512704498452377 0.049372655587599956 0.049372655587599956 \\
    32 0.99974390654697298 0.91785444992636589 1.0816333631675801 0.081889456620607093 0.081889456620607093 \\
    33 1.0127232473129004 0.93184237054868035 1.0936041240771206 0.080880876764220067 0.080880876764220178 \\
};
\nextgroupplot[title={Conventional hard seat},yticklabels={}]
\addplot+[
  only marks, mark=*, mark size=1.1pt, color=railConventional,
  mark options={solid},
  error bars/.cd, y dir=both, y explicit,
  error bar style={line width=.5pt},
  error mark options={rotate=90,mark size=1.25pt,line width=.5pt}
] table[row sep=\\,x=segments,y=alpha,y error minus=error_minus,y error plus=error_plus] {
    segments alpha ci_low ci_high error_minus error_plus \\
    3 0.72300835784724304 0.66409061756429433 0.78192609813019176 0.058917740282948716 0.058917740282948716 \\
    4 0.69501617924925763 0.63693149797714055 0.7531008605213747 0.058084681272117078 0.058084681272117078 \\
    5 0.72664369623122849 0.67387495985578127 0.7794124326066757 0.052768736375447212 0.052768736375447212 \\
    6 0.71816809674018811 0.67574499239241348 0.76059120108796274 0.042423104347774632 0.042423104347774632 \\
    7 0.75763911652666749 0.73046363554052218 0.78481459751281279 0.027175480986145306 0.027175480986145306 \\
    8 0.76899857972550201 0.73934047385253887 0.79865668559846514 0.029658105872963136 0.029658105872963136 \\
    9 0.77477688018111879 0.74594722482282261 0.80360653553941497 0.02882965535829618 0.02882965535829618 \\
    10 0.7855285603711013 0.76173820834512318 0.80931891239707943 0.023790352025978123 0.023790352025978123 \\
    11 0.8155749567655568 0.79815033107009992 0.83299958246101369 0.017424625695456886 0.017424625695456886 \\
    12 0.81630514780797747 0.79827462063510235 0.83433567498085259 0.018030527172875122 0.018030527172875122 \\
    13 0.82895544671746402 0.81785779132639802 0.84005310210853001 0.011097655391065997 0.011097655391065997 \\
    14 0.81990938226075671 0.80633156458849375 0.83348719993301967 0.01357781767226296 0.01357781767226296 \\
    15 0.82795829574158819 0.81682760227402751 0.83908898920914887 0.011130693467560682 0.011130693467560682 \\
    16 0.83519387580203397 0.82509420566305725 0.84529354594101069 0.010099670138976724 0.010099670138976724 \\
    17 0.83487735477551395 0.82001090555278222 0.84974380399824567 0.014866449222731726 0.014866449222731726 \\
    18 0.83286020370923242 0.82260794739636411 0.84311246002210072 0.010252256312868302 0.010252256312868302 \\
    19 0.83905878252263411 0.83147660967907389 0.84664095536619433 0.0075821728435602198 0.0075821728435602198 \\
    20 0.83563991486197886 0.82589391279114444 0.84538591693281329 0.0097460020708344253 0.0097460020708344253 \\
    21 0.83745708523700946 0.82937746283922542 0.84553670763479349 0.0080796223977840365 0.0080796223977840365 \\
    22 0.8248900701587103 0.80959861038814906 0.84018152992927153 0.015291459770561233 0.015291459770561233 \\
    23 0.83713014045327605 0.8303762813015253 0.8438839996050268 0.0067538591517507518 0.0067538591517507518 \\
    24 0.83996162720717182 0.83311341789007032 0.84680983652427333 0.0068482093171015057 0.0068482093171015057 \\
    25 0.83713468084905984 0.82834307061643575 0.84592629108168393 0.0087916102326240919 0.0087916102326240919 \\
    26 0.83707897347456028 0.82978395000345084 0.84437399694566972 0.0072950234711094408 0.0072950234711094408 \\
    27 0.8370762188381049 0.82687426240277295 0.84727817527343685 0.010201956435331949 0.010201956435331949 \\
    28 0.83782629412434872 0.83009604964385131 0.84555653860484614 0.0077302444804974169 0.0077302444804974169 \\
    29 0.83301127803680031 0.82151468819759288 0.84450786787600773 0.011496589839207427 0.011496589839207427 \\
    30 0.83034985319760624 0.81954491681254937 0.8411547895826631 0.010804936385056862 0.010804936385056862 \\
    31 0.84028049073741817 0.83414524955628255 0.84641573191855379 0.00613524118113562 0.00613524118113562 \\
    32 0.83796322163884185 0.82878590821504494 0.84714053506263876 0.0091773134237969067 0.0091773134237969067 \\
    33 0.83301935789277137 0.81454054880714755 0.8514981669783952 0.018478809085623826 0.018478809085623826 \\
    34 0.83527705638430116 0.82717108697438702 0.84338302579421531 0.0081059694099141488 0.0081059694099141488 \\
    35 0.83680342306016942 0.82550044059641403 0.8481064055239248 0.011302982463755384 0.011302982463755384 \\
    36 0.83634462699033918 0.8095148287438505 0.86317442523682786 0.026829798246488679 0.026829798246488679 \\
};
\end{groupplot}
\end{tikzpicture}
\caption{Benchmark Seat Estimates by Number of Segments}\label{fig:alpha-by-n}
\begin{minipage}{\textwidth}\footnotesize\textit{Notes:} Bars show 95\% confidence intervals.\end{minipage}
\end{figure}
\FloatBarrier

The estimates broadly rise and then flatten as segment counts increase. The estimated exponent for high-speed second-class fares is 0.885 at $n=3$ and approaches one as $n$ increases; the conventional hard-seat exponent rises from about 0.7 to 0.83--0.84. The figure omits high-speed estimates for $n\ge34$ and conventional estimates for $n\ge38$ because these groups contain very few services. Table~\ref{tab:exact-segment-count} in Appendix~\ref{sec:segment-details} reports the complete results and sample sizes.

To summarize the pattern with more balanced sample sizes, we form four groups separately for high-speed and conventional services. The cutoffs are the segment counts whose cumulative service counts are closest to 25\%, 50\%, and 75\% of each sample. Services with the same $n$ stay together, so group sizes are approximately equal. We balance the number of services because $n$ is a service characteristic, and services with more stops can contribute many more fare observations.

\begin{table}[htbp]\centering\footnotesize\singlespacing
\caption{Benchmark Seat Estimates by Segment-Count Quartile}\label{tab:stops-decomposition}
\begin{tabular}{lrrrrr}\toprule
\colheading{$n$} & \colheading{Services} & \colheading{Fares} & \colheading{$\hat\alpha$} & \colheading{95\% confidence interval} & \colheading{Within $R^2$} \\\midrule
\multicolumn{6}{l}{\textit{Panel A. High-speed second class}} \\
3--4 & 1,763 & 14,204 & 0.907 & [0.879, 0.935] & 0.950 \\
5--7 & 2,209 & 45,856 & 0.932 & [0.918, 0.946] & 0.959 \\
8--11 & 1,793 & 86,106 & 0.971 & [0.964, 0.978] & 0.977 \\
12+ & 1,795 & 294,275 & 0.990 & [0.986, 0.994] & 0.985 \\
\multicolumn{6}{l}{\textit{Panel B. Conventional hard seat}} \\
3--6 & 265 & 3,260 & 0.717 & [0.689, 0.745] & 0.918 \\
7--12 & 326 & 14,583 & 0.794 & [0.782, 0.807] & 0.964 \\
13--19 & 298 & 36,705 & 0.832 & [0.826, 0.838] & 0.985 \\
20+ & 295 & 91,319 & 0.835 & [0.831, 0.840] & 0.991 \\
\bottomrule\end{tabular}
\end{table}

Table~\ref{tab:stops-decomposition} shows that the pattern persists with these groups. The high-speed exponent rises from 0.907 to 0.990, while the conventional exponent rises from 0.717 to 0.835, with little further increase between its two highest-count groups.

The segment-count groups also differ in their service composition. C services account for 35.4\% of high-speed fare observations in the lowest-count group but only 5.8\% in the highest-count group; the corresponding share of numeric-code services among conventional observations falls from 26.0\% to 2.9\%. These categories have lower full-sample exponents than the other categories in their respective groups (Table~\ref{tab:basic-seat-groups}). Their declining shares suggest that changes in the mix of service categories may contribute to the higher pooled exponents at larger segment counts. The pattern describes differences across groups of services, rather than the effect of adding stops to a given service.

\subsubsection{Comparison by Product Classes}\label{sec:class-comparison}

We now extend the comparison from the benchmark seat products to all observed seat and sleeper classes and berth positions. Table~\ref{tab:all-seat-classes} reports the estimates for the seven high-speed and conventional service categories, covering 24 products. We use ``EMU sleeper'' for the 12306 \emph{dongwo} category, which is listed separately from first- and second-class sleepers. Each estimate uses the available fares for that product within the indicated category.

\begin{table}[!htbp]\centering\footnotesize\singlespacing\setlength{\tabcolsep}{3pt}
\caption{Product-Class Estimates across Service Categories}\label{tab:all-seat-classes}
\begin{tabular}{lrrrrrrr}\toprule
\colheading{Product} & \colheading{G} & \colheading{D} & \colheading{C} & \colheading{T} & \colheading{Z} & \colheading{K} & \colheading{Numeric} \\\midrule
\multicolumn{8}{l}{\textit{Panel A. Seat products}} \\
Second class & 0.993 & 0.984 & 0.878 & --- & --- & --- & --- \\
First class & 0.994 & 0.985 & 0.909 & --- & --- & --- & --- \\
Business class & 0.998 & 0.963 & 0.951 & --- & --- & --- & --- \\
Premium first class & 0.993 & 0.950 & 0.932 & --- & --- & --- & --- \\
Superior class & 0.991 & 0.845 & 0.878 & --- & --- & --- & --- \\
Multi-function seat & 0.876 & --- & --- & --- & --- & --- & --- \\
Hard seat & --- & --- & --- & 0.837 & 0.835 & 0.832 & 0.733 \\
Soft seat & --- & --- & --- & 0.748 & 0.862 & 0.801 & 0.803 \\
First-class soft seat & --- & --- & --- & 0.940 & --- & --- & --- \\
Second-class soft seat & --- & --- & --- & 0.930 & --- & --- & --- \\
\addlinespace[3pt]
\multicolumn{8}{l}{\textit{Panel B. Sleeper products}} \\
EMU sleeper, upper & 0.630 & 0.511 & --- & --- & --- & --- & --- \\
EMU sleeper, lower & 0.624 & 0.511 & --- & --- & --- & --- & --- \\
First-class sleeper, upper & --- & 0.494 & 0.201 & --- & --- & --- & --- \\
First-class sleeper, lower & --- & 0.495 & 0.201 & --- & --- & --- & --- \\
Second-class sleeper, upper & --- & 0.495 & 0.201 & --- & --- & --- & --- \\
Second-class sleeper, middle & --- & 0.494 & 0.201 & --- & --- & --- & --- \\
Second-class sleeper, lower & --- & 0.495 & 0.201 & --- & --- & --- & --- \\
Hard sleeper, upper & --- & --- & --- & 0.581 & 0.619 & 0.545 & 0.345 \\
Hard sleeper, middle & --- & --- & --- & 0.567 & 0.607 & 0.529 & 0.327 \\
Hard sleeper, lower & --- & --- & --- & 0.564 & 0.605 & 0.526 & 0.321 \\
Soft sleeper, upper & --- & --- & --- & 0.607 & 0.635 & 0.567 & 0.406 \\
Soft sleeper, lower & --- & --- & --- & 0.602 & 0.631 & 0.561 & 0.396 \\
Deluxe soft sleeper, upper & --- & --- & --- & 0.598 & 0.630 & 0.428 & --- \\
Deluxe soft sleeper, lower & --- & --- & --- & 0.592 & 0.624 & 0.415 & --- \\
\bottomrule\end{tabular}
\begin{minipage}{\textwidth}\footnotesize\textit{Notes:} Entries report $\hat\alpha$; dashes indicate no observations. Table~\ref{tab:all-class-details} provides more details.\end{minipage}
\end{table}

The differences between seat and sleeper products are more pronounced than those among the main high-speed seat classes.

On G services, second, first, and business class all have exponents close to one. For these three classes, the D estimates range from 0.963 to 0.985, whereas the C estimates range from 0.878 for second class to 0.951 for business class. Other seated products show more variation. For example, soft seats are more degressive than hard seats on T services (0.748 versus 0.837), but less degressive on Z services (0.862 versus 0.835). Thus a higher accommodation class does not imply a uniform change in degression.

Sleeper exponents are lower than seat exponents in both high-speed and conventional categories. EMU sleeper exponents are 0.624--0.630 on G services and about 0.511 on D services. First- and second-class sleepers have exponents near 0.495 on D services and 0.201 on C services. On conventional T, Z, and K services, hard-seat exponents are 0.832--0.837, compared with 0.526--0.635 for hard and soft sleepers. On numeric-code services, the corresponding estimates are 0.733 for hard seats and 0.321--0.406 for sleepers.

One possible explanation lies in the additional services provided with sleeping accommodation. Providing and preparing bedding, for example, may involve costs that vary little with trip distance. If these costs enter the fare as a fixed charge per trip, that component contributes proportionally more to short-trip fares and lowers the distance elasticity of the total fare. Suppose doubling distance raises the seat fare from 100 to 200 yuan. Adding a fixed charge of 50 yuan gives sleeper fares of 150 and 250 yuan, an increase of about 67\% instead of 100\%.

The seat and sleeper samples also differ in the services represented. Many services in the seat sample have no sleeper fares, while some services in the sleeper sample have no seat fares. Services offering both products can have different route lengths. For example, G services offering both second-class seats and EMU sleepers have a median route length of 1,662 km, compared with 860 km in the full G second-class sample; for K hard sleepers, the corresponding medians are 1,417 and 1,135 km. Section~\ref{sec:category-distance} showed that estimates can change with the services selected by route length. We therefore examine whether the stronger degression of sleeper fares persists when seats and sleepers are compared on services offering both products.

For each seat--sleeper pair, we select services with observed fares for both products and re-estimate the model separately for each product. We compare second class with each high-speed sleeper product, and hard seats with hard and soft sleepers in each conventional category. Table~\ref{tab:common-service-sleepers} reports the resulting estimates.

\begin{table}[!htbp]\centering\footnotesize\singlespacing\setlength{\tabcolsep}{3pt}
\caption{Seat--Sleeper Estimates on Common Services}\label{tab:common-service-sleepers}
\begin{tabular}{llrrrrr}\toprule
 & & \multicolumn{2}{c}{Full samples} & \multicolumn{2}{c}{Common services} & \\
\cmidrule(lr){3-4}\cmidrule(lr){5-6}
\colheading{Category} & \colheading{Sleeper product} & \colheading{Seat} & \colheading{Sleeper} & \colheading{Seat} & \colheading{Sleeper} & \colheading{Services} \\\midrule
G & EMU sleeper & 0.993 & 0.624--0.630 & 0.788 & 0.624--0.630 & 6 \\
D & EMU sleeper & 0.984 & 0.511 & 0.945 & 0.518 & 47 \\
D & First-/second-class sleeper & 0.984 & 0.494--0.495 & 0.995 & 0.494--0.495 & 113 \\
C & First-/second-class sleeper & 0.878 & 0.201 & 0.988 & 0.201 & 9 \\
\addlinespace[4pt]
T & Hard sleeper & 0.837 & 0.564--0.581 & 0.837 & 0.564--0.581 & 85 \\
T & Soft sleeper & 0.837 & 0.602--0.607 & 0.839 & 0.602--0.607 & 77 \\
Z & Hard sleeper & 0.835 & 0.605--0.619 & 0.836 & 0.608--0.622 & 107 \\
Z & Soft sleeper & 0.835 & 0.631--0.635 & 0.835 & 0.634--0.638 & 106 \\
K & Hard sleeper & 0.832 & 0.526--0.545 & 0.835 & 0.526--0.545 & 638 \\
K & Soft sleeper & 0.832 & 0.561--0.567 & 0.836 & 0.561--0.568 & 564 \\
Numeric & Hard sleeper & 0.733 & 0.321--0.345 & 0.832 & 0.321--0.345 & 25 \\
Numeric & Soft sleeper & 0.733 & 0.396--0.406 & 0.828 & 0.396--0.406 & 13 \\
\bottomrule\end{tabular}
\begin{minipage}{\textwidth}\footnotesize\textit{Notes:} Entries report $\hat\alpha$. The seat product is second class for G/D/C and hard seat for T/Z/K and numeric-code services. The Services column reports the number of services offering both compared products. Table~\ref{tab:common-service-details} reports individual estimates, confidence intervals, and fare counts.\end{minipage}
\end{table}

Sleeper exponents remain below the corresponding seat exponents in every common-service comparison, while the changes in the gaps differ across products. The gaps narrow for G and D EMU sleepers. On G services, the second-class exponent falls from 0.993 to 0.788, while the sleeper exponents remain at 0.624--0.630. The gap therefore declines from about 0.36--0.37 to 0.16. For D EMU sleepers, the seat exponent falls from 0.984 to 0.945 and the sleeper exponent rises from 0.511 to 0.518, reducing the gap from 0.473 to about 0.427. These contrasts are sensitive to the services represented, especially for G EMU sleepers.

The gaps widen for the other high-speed sleeper products. On D services offering first- and second-class sleepers, the second-class seat exponent rises to 0.995, while sleeper exponents remain near 0.495. On C services, the seat exponent rises from 0.878 to 0.988, while sleeper exponents remain near 0.201. The G and C comparisons involve only six and nine services, respectively, so their point estimates and confidence intervals warrant caution.

Among conventional services, the T, Z, and K gaps change by at most 0.004. The numeric-code gaps widen more substantially: the hard-seat exponent rises from 0.733 to 0.832 on services with hard sleepers and to 0.828 on services with soft sleepers, while the sleeper estimates are unchanged. The seat--sleeper contrasts are therefore largely unchanged for T, Z, and K and more pronounced for numeric-code services.

The product comparisons reveal two patterns: upgrades among seat classes do not correspond to a uniform change in degression, whereas sleeper exponents are consistently below the corresponding seat estimates, including on common services. The size of the seat--sleeper contrast responds differently to service selection across products. The lower sleeper exponents persist when the comparison is restricted to a common set of services. The persistent contrasts are consistent with the different nature of seated travel and sleeping accommodation, while the fixed-charge mechanism remains a possible explanation.

\FloatBarrier

\subsection{Robustness to the Cost Proxy}\label{sec:time-proxy}

We assess whether the benchmark comparisons in Table~\ref{tab:basic-seat-groups} depend on using distance to approximate trip cost. We replace log distance with log scheduled travel time, measured from departure at the origin to arrival at the destination and accounting for overnight trips. The fare observations, service categories, products, fixed effects, and estimation procedure are otherwise unchanged. Table~\ref{tab:time-proxy} follows the same presentation as Table~\ref{tab:basic-seat-groups}.

\begin{table}[htbp]\centering\setlength{\tabcolsep}{4pt}\footnotesize\singlespacing
\caption{Benchmark Seat Estimates Using Travel Time}\label{tab:time-proxy}
\begin{tabular}{llrrrrr}\toprule
\colheading{Group} & \colheading{Product} & \colheading{Fares} & \colheading{Services} & \colheading{$\hat\alpha$} & \colheading{95\% confidence interval} & \colheading{Within $R^2$} \\
\midrule
G/D/C & Second class & 440,441 & 7,560 & 0.992 & [0.987, 0.997] & 0.950 \\
T/Z/K + numeric & Hard seat & 145,867 & 1,184 & 0.814 & [0.810, 0.817] & 0.974 \\
\midrule
G & Second class & 272,269 & 3,800 & 1.007 & [1.002, 1.013] & 0.947 \\
D & Second class & 120,712 & 2,044 & 0.990 & [0.985, 0.996] & 0.968 \\
C & Second class & 47,460 & 1,716 & 0.896 & [0.876, 0.916] & 0.919 \\
T & Hard seat & 13,041 & 96 & 0.829 & [0.823, 0.835] & 0.982 \\
Z & Hard seat & 16,134 & 112 & 0.825 & [0.818, 0.832] & 0.979 \\
K & Hard seat & 109,783 & 778 & 0.816 & [0.812, 0.820] & 0.976 \\
Numeric & Hard seat & 6,909 & 198 & 0.692 & [0.664, 0.720] & 0.903 \\
S & Second class & 16,827 & 577 & 0.673 & [0.611, 0.735] & 0.782 \\
S & Hard seat & 84 & 9 & 0.349 & [0.279, 0.419] & 0.870 \\
Y & Hard seat & 269 & 6 & 0.765 & [0.717, 0.812] & 0.938 \\
\bottomrule\end{tabular}
\begin{minipage}{\textwidth}\footnotesize\textit{Notes:} Each row uses the same observations and specification as the corresponding row in Table~\ref{tab:basic-seat-groups}, replacing log distance with log scheduled travel time.\end{minipage}
\end{table}

The principal differences across service categories persist when travel time replaces distance. The pooled exponent is 0.992 for high-speed second class and 0.814 for conventional hard seats, compared with distance-based estimates of 0.980 and 0.829. Within the high-speed group, G and D remain close to proportionality, while C has a lower exponent of 0.896. T, Z, and K remain close together, at 0.816--0.829, above the numeric-code estimate of 0.692. The S and Y results also retain their broad ordering. The time model fits the benchmark groups closely, with within-service $R^2$ values of 0.950 and 0.974, although these are somewhat lower than under the distance specification.

The G estimate is slightly above one, at 1.007. A nearly proportional fare--distance relationship can produce a time exponent above one when longer trips have higher average speeds: time then rises less than proportionally with distance. The change of proxy therefore preserves the main high-speed--conventional contrast without requiring identical exponents.

\FloatBarrier

\subsection{Discussion}

The comparisons reveal distinct patterns in how published fares treat additional distance. High-speed second-class fares are nearly proportional to distance, while conventional hard seats give longer trips a larger reduction in fares per kilometer. Similar exponents across the main G seat classes show that differentiation in accommodation can coexist with similar degrees of degression. The seat--sleeper comparisons reveal a different pattern: sleeper fares have lower exponents, including on services offering both products. A common measure thus makes differences in fare structure visible alongside differences in the products and institutions under which those fares are set.

A normalized example shows the magnitude of the difference. Consider a 1,000-km line with a full-route fare of 1,000 yuan. Applying $\alpha=0.980$ gives a 500-km fare of about 507 yuan; applying $\alpha=0.829$ gives about 563 yuan. With the full-route price held fixed, stronger degression raises the half-route fare and brings the charges for short and long trips closer together. Longer trips consequently enjoy a larger unit-price advantage. This comparison isolates relative payment burdens; it does not imply that conventional tickets cost more in absolute terms than high-speed tickets.

The pooled exponent is a weighted average of the slopes within individual services, with weights determined by the number of fare observations and the within-service variance of log distance. Selecting services by route length changes the services represented and their relative weights, while leaving the observations within each retained service intact. The common-service comparisons likewise change the services represented in each product sample.

The degree of degression and the fit of the power form describe different features of a fare schedule. A lower exponent indicates stronger degression; the lower within-service $R^2$ values for some sleeper products indicate that the power form summarizes those schedules less closely (Table~\ref{tab:all-class-details}). The institutional explanations above interpret observed patterns, while identifying the effects of pricing reforms or evaluating passenger welfare would require additional evidence. The confidence intervals are conditional on the observed sample and mileage.

Taken together, the findings show that a common measure of degression can reveal different pricing choices across institutional settings and products. Near-proportional high-speed fares accord with the historical use of per-kilometer rates and coexist with enterprise pricing, while stronger degression for conventional hard seats accords with their public-service role. Some category and product contrasts change with the services represented, whereas others persist. The empirical value of the power rule lies in measuring these differences and relating them to the pricing arrangements and service functions they accompany.
\endgroup

\section{Concluding Remarks}\label{sec:conclusion}

The power rule connects a normative choice in fare design with a measurable feature of existing tariffs. Degressive Pricing, Scale Consistency, and Fare Boundedness characterize a one-parameter family on lines with at least three segments. Within this family, a lower $\alpha$ gives more costly trips a larger relative reduction in the fare per unit of cost. The axioms thus determine the form of the tariff while leaving the pricing authority free to choose its degree of degression.

Fitting the same rule to published fares reveals substantial differences across railway products. With distance as a proxy for cost, the estimated exponent is 0.980 for high-speed second class and 0.829 for conventional hard seats. The main G seat classes have very similar exponents close to one and therefore exhibit similarly weak distance degression. Sleeping accommodation is considerably more degressive. Restricting comparisons to services offering both seats and sleepers narrows the gaps between second-class seats and EMU sleepers on G and D services, while the gaps persist for other high-speed sleepers and conventional sleeping accommodation.

The same parameter can therefore be used to choose a degree of degression for a new tariff or to measure it in an existing one. It makes explicit how a fare schedule distributes relative charges across trips with different costs, separating that choice from the overall price level. Extending the framework to branching networks and incorporating direct cost and passenger-demand information would allow this distributional choice to be studied over a wider range of trips and related to its revenue and welfare consequences.

\medskip\noindent\textit{Data and Code Availability.}
The replication package provides code to collect fares and timetables, match them to Lulutong mileage records, construct the estimation sample, and reproduce the regressions, tables, and figure. We cannot publicly redistribute the data collected from 12306 under the platform's terms. Exact replication requires the original October 2026 observations and the corresponding Lulutong records.

\FloatBarrier
\appendix
\makeatletter
\renewcommand\p@subsection{}
\makeatother

\section{Proofs}
\label{sec:appendix}

\subsection{Proof of Theorem~\ref{thm:main}}
\label{app:proof-thm1}

\noindent We show that DP, SC, and FB imply the power representation.
Suppose that $n\ge3$ and that $p$ satisfies DP, SC, and FB.
The argument has four steps.

\medskip\noindent Step 1. We show that relative fares depend only on cost shares.
Fix a proper trip $ij\ne0n$.
If $C_{ij}(\vc)/C_{0n}(\vc)=C_{ij}(\vc')/C_{0n}(\vc')$, then
$\frac{C_{ij}(\vc')}{C_{ij}(\vc)}=\frac{C_{0n}(\vc')}{C_{0n}(\vc)}$.
Applying SC to $ij$ and $0n$ gives
$p_{ij}(\vc')/p_{ij}(\vc)=p_{0n}(\vc')/p_{0n}(\vc)$.
Thus the relative fare depends only on the cost share.
Every $r\in(0,1)$ is attainable as this cost share: allocate total cost $r$ to the segments in $ij$ and total cost $1-r$ to the remaining segments, with all segment costs strictly positive.
Consequently, there exists $g_{ij}:(0,1)\to\mathbb{R}_{++}$ such that
$\frac{p_{ij}(\vc)}{p_{0n}(\vc)}=g_{ij}\!\left(\frac{C_{ij}(\vc)}{C_{0n}(\vc)}\right)$.
Comparing $ij$ with the full route under DP gives the lower bound, and FB gives the upper bound:
\begin{equation}\label{eq:main-share-bounds}
r\le g_{ij}(r)\le1\qquad\text{for every }r\in(0,1).
\end{equation}

\medskip\noindent Step 2. We show that all proper trips share a common power exponent.

\medskip\noindent Step 2.1. We show that the relative fare for trip $01$ admits a multiplicative scaling function.
Fix $\lambda>0$ and set $b_\lambda=\min\{1,\lambda^{-1}\}$.
For any $r,s>0$ with $r+s<b_\lambda$, construct two cost vectors by setting
$c_1=r$, $c_2=s$, and $c_k=(1-r-s)/(n-2)$ for $k=3,\ldots,n$ in the first vector. For the second vector, set $c'_1=\lambda r$, $c'_2=\lambda s$, and $c'_k=[1-\lambda(r+s)]/(n-2)$ for $k=3,\ldots,n$.
The assumption $n\ge3$ ensures that these vectors are well defined; all coordinates are strictly positive and $C_{0n}(\vc)=C_{0n}(\vc')=1$.
The costs of $01$ and $12$ both change by the factor $\lambda$.
Applying SC and Step 1, then cancelling the common factor $p_{0n}(\vc')/p_{0n}(\vc)$, gives
\begin{equation}\label{eq:main-pair-scaling}
\frac{g_{01}(\lambda r)}{g_{01}(r)}
=
\frac{g_{12}(\lambda s)}{g_{12}(s)}.
\end{equation}
To show that the multiplier is independent of the base point, take any $r,u\in(0,b_\lambda)$ and choose
$0<s<b_\lambda-\max\{r,u\}$.
Applying \eqref{eq:main-pair-scaling} to $(r,s)$ and $(u,s)$ gives
$\frac{g_{01}(\lambda r)}{g_{01}(r)} = \frac{g_{12}(\lambda s)}{g_{12}(s)} = \frac{g_{01}(\lambda u)}{g_{01}(u)}$.
Hence there is a function $h:(0,\infty)\to\mathbb{R}_{++}$ satisfying
\begin{equation}\label{eq:main-scaling-function}
g_{01}(\lambda r)=h(\lambda)g_{01}(r)
\qquad\text{whenever }\lambda>0\text{ and }r,\lambda r\in(0,1).
\end{equation}
For arbitrary $\lambda,\mu>0$, choose $r>0$ sufficiently small that
$r,\mu r,\lambda\mu r\in(0,1)$.
Applying \eqref{eq:main-scaling-function} directly and in two stages yields
$h(\lambda\mu)g_{01}(r) =g_{01}(\lambda\mu r) =h(\lambda)h(\mu)g_{01}(r)$.
Positivity of $g_{01}(r)$ implies $h(\lambda\mu)=h(\lambda)h(\mu)$ on $(0,\infty)$.

The fare bounds in \eqref{eq:main-share-bounds} make this multiplicative function locally bounded.
Specifically, fixing $r=1/4$ gives $\frac18\le\frac{\lambda}{4} \le h(\lambda) =\frac{g_{01}(\lambda/4)}{g_{01}(1/4)} \le4$ for every $\lambda\in[1/2,2]$.
Thus $H(t)=\log h(e^t)$ is additive on $\mathbb{R}$ and bounded on a neighborhood of zero.
Any solution to the additive Cauchy equation that is bounded on a neighborhood of zero is linear \citep*{aczel1966lectures}, so $H(t)=\alpha t$ for some $\alpha\in\mathbb{R}$, and therefore $h(\lambda)=\lambda^\alpha$ for every $\lambda>0$.
Fixing $r_0\in(0,1)$ and applying \eqref{eq:main-scaling-function} with $\lambda=r/r_0$ gives
$g_{01}(r)=a_{01}r^\alpha$ for $0<r<1$, where $a_{01}=g_{01}(r_0)/r_0^\alpha>0$.

\medskip\noindent Step 2.2. We show that the same exponent applies to every single-segment trip.
Fix $k\in\{2,\ldots,n\}$, $\lambda>0$, and $r,\lambda r\in(0,1)$.
Choose $s>0$ so small that $r+s<\min\{1,\lambda^{-1}\}$.
Construct two cost vectors, each with $C_{0n}=1$, by assigning costs $s$ and $r$ to segments $1$ and $k$ in the first vector and $\lambda s$ and $\lambda r$ to those segments in the second.
Distribute the respective residual costs equally among the other $n-2$ segments.
All costs are strictly positive, so SC gives
$\frac{g_{k-1,k}(\lambda r)}{g_{k-1,k}(r)} = \frac{g_{01}(\lambda s)}{g_{01}(s)} =\lambda^\alpha$.
Fixing a base point as in Step 2.1 yields $g_{k-1,k}(r)=a_{k-1,k}r^\alpha$ with $a_{k-1,k}>0$.

\medskip\noindent Step 2.3. We show that the same exponent applies to every remaining proper trip.
Let $ij$ be a proper trip containing $m=j-i\ge2$ segments, and select $k\in\{i+1,\ldots,j\}$.
Fix $\lambda>0$ and $r,\lambda r\in(0,1)$, and choose $s\in(0,r)$.
In the first cost vector, assign cost $s$ to segment~$k$, cost $(r-s)/(m-1)$ to each other segment in $ij$, and cost $(1-r)/(n-m)$ to each segment outside $ij$.
In the second vector, multiply all costs within $ij$ by $\lambda$ and assign cost $(1-\lambda r)/(n-m)$ to each segment outside $ij$.
Since $2\le m\le n-1$, both vectors are strictly positive and have total cost one.
The costs of trips $ij$ and $(k-1)k$ both change by the factor $\lambda$, so SC and Step 2.2 give
$\frac{g_{ij}(\lambda r)}{g_{ij}(r)} = \frac{g_{k-1,k}(\lambda s)}{g_{k-1,k}(s)} =\lambda^\alpha$.
Fixing a base point once again shows that $g_{ij}(r)=a_{ij}r^\alpha$ for some $a_{ij}>0$.
Steps 2.1--2.3 therefore give a common exponent for all proper trips.

\medskip\noindent Step 3. We show that the exponent belongs to $[0,1]$.
By \eqref{eq:main-share-bounds} and Step 2, for every proper trip $ij$,
$r^{1-\alpha}\le a_{ij}\le r^{-\alpha}$ for $0<r<1$.
If $\alpha>1$, the lower bound diverges as $r\downarrow0$, contradicting finiteness of $a_{ij}$.
If $\alpha<0$, the upper bound converges to zero as $r\downarrow0$, contradicting $a_{ij}>0$.
Hence $\alpha\in[0,1]$.

\medskip\noindent Step 4. We show that all trip-specific coefficients equal one.
Letting $r\uparrow1$ in the same bounds gives $1\le a_{ij}\le1$, so $a_{ij}=1$ for every proper trip.
These inequalities establish the power form for every relative-fare function throughout $(0,1)$.
Thus
$\frac{p_{ij}(\vc)}{p_{0n}(\vc)}=\left(\frac{C_{ij}(\vc)}{C_{0n}(\vc)}\right)^\alpha$
for every proper trip $ij$ and every strictly positive cost vector $\vc$.
For the full route, both sides equal one. This completes the necessity argument.

\medskip\noindent We show that the power representation satisfies DP, SC, and FB.
Let $p_{0n}:\mathbb{R}_{++}^n\to\mathbb{R}_{++}$ be any positive full-route fare function, let $\alpha\in[0,1]$, and define
$p_{ij}(\vc)=p_{0n}(\vc)[C_{ij}(\vc)/C_{0n}(\vc)]^\alpha$ for every trip $ij$.
For $ij=0n$, this formula is an identity.
Since $C_{ij}(\vc)/C_{0n}(\vc)\le1$ and $\alpha\ge0$, FB holds.
Moreover,
$\frac{p_{ij}(\vc)}{C_{ij}(\vc)} =\frac{p_{0n}(\vc)}{C_{0n}(\vc)} \left(\frac{C_{ij}(\vc)}{C_{0n}(\vc)}\right)^{\alpha-1}$.
For fixed $\vc$, this expression is non-increasing in $C_{ij}(\vc)$ because $\alpha\le1$, which proves DP.
Finally,
$\frac{p_{ij}(\vc')}{p_{ij}(\vc)} =\frac{p_{0n}(\vc')}{p_{0n}(\vc)} \left(\frac{C_{0n}(\vc)}{C_{0n}(\vc')}\right)^\alpha \left(\frac{C_{ij}(\vc')}{C_{ij}(\vc)}\right)^\alpha$.
The first two factors are common to all trips, so equal proportional changes in trip costs imply equal proportional changes in fares, proving SC.
This completes the sufficiency argument.

\subsection{Proof of Theorem~\ref{thm:n2}}
\label{app:proof-thm2}
	\medskip\noindent We show that the stated representation and conditions (i) and (ii) imply DP, SC, and FB.
	Let $f_1,f_2:(0,1)\to(0,1]$ represent relative fares as stated in the theorem and satisfy conditions~(i) and~(ii).
	For any $\vc\in\mathbb{R}_{++}^2$, let $x = C_{01}(\vc)/C_{02}(\vc)$, so that $C_{12}(\vc)/C_{02}(\vc) = 1-x$.
	We verify the three axioms.

	\medskip\noindent We show that FB holds. For each $\vc$, the required inequalities are $p_{01}(\vc) \le p_{02}(\vc)$ and $p_{12}(\vc) \le p_{02}(\vc)$.
	Since $f_1(x) \le 1$ and $f_2(1-x) \le 1$ by condition~(i), we have
	$p_{01}(\vc) = p_{02}(\vc) f_1(x) \le p_{02}(\vc)$ and $p_{12}(\vc) = p_{02}(\vc) f_2(1-x) \le p_{02}(\vc)$.

	\medskip\noindent We show that SC holds. It suffices to show that, for any $\vc$ and $\vc'$, (1) $\frac{C_{01}(\vc')}{C_{01}(\vc)} = \frac{C_{02}(\vc')}{C_{02}(\vc)}$ $\Rightarrow$ $\frac{p_{01}(\vc')}{p_{01}(\vc)} = \frac{p_{02}(\vc')}{p_{02}(\vc)}$, (2) $\frac{C_{12}(\vc')}{C_{12}(\vc)} = \frac{C_{02}(\vc')}{C_{02}(\vc)}$ $\Rightarrow$ $\frac{p_{12}(\vc')}{p_{12}(\vc)} = \frac{p_{02}(\vc')}{p_{02}(\vc)}$, and (3) $\frac{C_{01}(\vc')}{C_{01}(\vc)} = \frac{C_{12}(\vc')}{C_{12}(\vc)}$ $\Rightarrow$ $\frac{p_{01}(\vc')}{p_{01}(\vc)} = \frac{p_{12}(\vc')}{p_{12}(\vc)}$.
	For (1), $\frac{C_{01}(\vc')}{C_{01}(\vc)} = \frac{C_{02}(\vc')}{C_{02}(\vc)}$ gives $\frac{C_{01}(\vc')}{C_{02}(\vc')} = \frac{C_{01}(\vc)}{C_{02}(\vc)}$, i.e., $x' = x$.
	Hence $\frac{p_{01}(\vc')}{p_{01}(\vc)} = \frac{p_{02}(\vc')f_1(x')}{p_{02}(\vc)f_1(x)} = \frac{p_{02}(\vc')}{p_{02}(\vc)}$.
	The same argument applied to (2) yields $\frac{p_{12}(\vc')}{p_{12}(\vc)} = \frac{p_{02}(\vc')}{p_{02}(\vc)}$.
	For (3), $\frac{C_{01}(\vc')}{C_{01}(\vc)} = \frac{C_{12}(\vc')}{C_{12}(\vc)} = \lambda$ for some $\lambda>0$.
	Hence $C_{02}(\vc') = C_{01}(\vc') + C_{12}(\vc') = \lambda C_{01}(\vc) + \lambda C_{12}(\vc) = \lambda C_{02}(\vc)$,
	which gives $\frac{C_{02}(\vc')}{C_{02}(\vc)} = \lambda$ and hence $x' = \frac{C_{01}(\vc')}{C_{02}(\vc')} = \frac{\lambda C_{01}(\vc)}{\lambda C_{02}(\vc)} = x$.
	Therefore $\frac{p_{01}(\vc')}{p_{01}(\vc)} = \frac{p_{02}(\vc')f_1(x)}{p_{02}(\vc)f_1(x)} = \frac{p_{02}(\vc')}{p_{02}(\vc)}$ and $\frac{p_{12}(\vc')}{p_{12}(\vc)} = \frac{p_{02}(\vc')f_2(1-x)}{p_{02}(\vc)f_2(1-x)} = \frac{p_{02}(\vc')}{p_{02}(\vc)}$, which establishes the required equality.

	\medskip\noindent We show that DP holds.
	It suffices to show that, for any $\vc$, (1) $\frac{p_{02}(\vc)}{C_{02}(\vc)} \le \frac{p_{01}(\vc)}{C_{01}(\vc)}$, (2) $\frac{p_{02}(\vc)}{C_{02}(\vc)} \le \frac{p_{12}(\vc)}{C_{12}(\vc)}$, (3) $C_{01}(\vc) \ge C_{12}(\vc)$ $\Rightarrow$ $\frac{p_{01}(\vc)}{C_{01}(\vc)} \le \frac{p_{12}(\vc)}{C_{12}(\vc)}$, and (4) $C_{01}(\vc) \le C_{12}(\vc)$ $\Rightarrow$ $\frac{p_{12}(\vc)}{C_{12}(\vc)} \le \frac{p_{01}(\vc)}{C_{01}(\vc)}$.
	For (1), $\frac{p_{01}(\vc)}{C_{01}(\vc)} = \frac{p_{02}(\vc)f_1(x)}{x\,C_{02}(\vc)} = \frac{p_{02}(\vc)}{C_{02}(\vc)} \cdot \frac{f_1(x)}{x}$.
	Condition~(i) gives $f_1(x) \ge x$, so $\frac{f_1(x)}{x} \ge 1$ and (1) follows.
	For (2), $\frac{p_{12}(\vc)}{C_{12}(\vc)} = \frac{p_{02}(\vc)f_2(1-x)}{(1-x)\,C_{02}(\vc)} = \frac{p_{02}(\vc)}{C_{02}(\vc)} \cdot \frac{f_2(1-x)}{1-x}$.
	Condition~(i) gives $f_2(1-x) \ge 1-x$, so $\frac{f_2(1-x)}{1-x} \ge 1$ and (2) follows.
	For (3), $C_{01}(\vc) \ge C_{12}(\vc)$ implies $x \ge 1/2$.
	Using $\frac{p_{01}(\vc)}{C_{01}(\vc)} = \frac{p_{02}(\vc)}{C_{02}(\vc)} \cdot \frac{f_1(x)}{x}$ and $\frac{p_{12}(\vc)}{C_{12}(\vc)} = \frac{p_{02}(\vc)}{C_{02}(\vc)} \cdot \frac{f_2(1-x)}{1-x}$,
	condition~(ii) gives $\frac{f_1(x)}{x} \le \frac{f_2(1-x)}{1-x}$, so (3) follows.
	For (4), $C_{01}(\vc) \le C_{12}(\vc)$ implies $x \le 1/2$ and condition~(ii) gives $\frac{f_1(x)}{x} \ge \frac{f_2(1-x)}{1-x}$, so (4) follows.

	\medskip\noindent We show that DP, SC, and FB imply the stated representation and conditions (i) and (ii).
	Let $p$ satisfy DP, SC, and FB.
	We construct $f_1$ and $f_2$ and verify conditions~(i) and~(ii).

	Take $\vc, \vc'\in\mathbb{R}_{++}^2$ satisfying $\frac{C_{01}(\vc)}{C_{02}(\vc)} = \frac{C_{01}(\vc')}{C_{02}(\vc')}$.
	Rearranging gives $\frac{C_{01}(\vc')}{C_{01}(\vc)} = \frac{C_{02}(\vc')}{C_{02}(\vc)}$.
	Applying SC to the pair of trips $01$ and $02$ yields $\frac{p_{01}(\vc')}{p_{01}(\vc)} = \frac{p_{02}(\vc')}{p_{02}(\vc)}$, which rearranges to $\frac{p_{01}(\vc')}{p_{02}(\vc')} = \frac{p_{01}(\vc)}{p_{02}(\vc)}$.
	Since $\vc$ and $\vc'$ are arbitrary, the ratio $p_{01}(\vc)/p_{02}(\vc)$ depends only on $C_{01}(\vc)/C_{02}(\vc)$.
	Hence there exists a function $f_1:(0,1)\to\mathbb{R}_{++}$ such that $\frac{p_{01}(\vc)}{p_{02}(\vc)} = f_1\!\left(\frac{C_{01}(\vc)}{C_{02}(\vc)}\right)$ for all $\vc\in\mathbb{R}_{++}^2$.
	The same construction applied to $12$ and $02$ yields a function $f_2:(0,1)\to\mathbb{R}_{++}$ such that $\frac{p_{12}(\vc)}{p_{02}(\vc)} = f_2\!\left(\frac{C_{12}(\vc)}{C_{02}(\vc)}\right)$.

	For any $\vc\in\mathbb{R}_{++}^2$, write $x = C_{01}(\vc)/C_{02}(\vc) \in (0,1)$.
	FB gives $p_{01}(\vc) \le p_{02}(\vc)$ and $p_{12}(\vc) \le p_{02}(\vc)$, so $f_1(x) \le 1$ and $f_2(1-x) \le 1$.

	Since $C_{02}(\vc) > C_{01}(\vc)$, DP requires $\frac{p_{02}(\vc)}{C_{02}(\vc)} \le \frac{p_{01}(\vc)}{C_{01}(\vc)}$.
	Substituting $p_{01}(\vc) = p_{02}(\vc) f_1(x)$ and $C_{01}(\vc) = x\,C_{02}(\vc)$ gives $\frac{p_{02}(\vc)}{C_{02}(\vc)} \le \frac{p_{02}(\vc) f_1(x)}{x\,C_{02}(\vc)}$, i.e., $1 \le \frac{f_1(x)}{x}$.
	Hence $f_1(x) \ge x$.
	The same argument for $12$ gives $f_2(1-x) \ge 1-x$.
	This establishes condition~(i): $x \le f_i(x) \le 1$ for $i=1,2$ and all $x\in(0,1)$.

	Now consider the comparison between trips $01$ and $12$.
	If $C_{01}(\vc) \ge C_{12}(\vc)$, then $x \ge 1/2$, and DP requires $\frac{p_{01}(\vc)}{C_{01}(\vc)} \le \frac{p_{12}(\vc)}{C_{12}(\vc)}$.
	Substituting $p_{01} = p_{02}f_1(x)$, $C_{01} = x C_{02}$ and $p_{12} = p_{02}f_2(1-x)$, $C_{12} = (1-x)C_{02}$ gives
	$\frac{f_1(x)}{x} \le \frac{f_2(1-x)}{1-x}$.
	If $C_{01}(\vc) \le C_{12}(\vc)$, then $x \le 1/2$, and DP requires $\frac{p_{12}(\vc)}{C_{12}(\vc)} \le \frac{p_{01}(\vc)}{C_{01}(\vc)}$, which gives $\frac{f_1(x)}{x} \ge \frac{f_2(1-x)}{1-x}$.
	This is condition~(ii).

\subsection{Proof of Lemma~\ref{lem:decompose}}
\label{app:proof-decomp}

\noindent We show that SC implies RSI and IIC.
Suppose that $p$ satisfies SC.
Fix $\vc\in\mathbb{R}_{++}^n$, $\lambda>0$, and a trip $ij$.
Every trip cost is homogeneous of degree one in $\vc$, so
$\frac{C_{ij}(\lambda \vc)}{C_{ij}(\vc)} =\lambda =\frac{C_{0n}(\lambda \vc)}{C_{0n}(\vc)}$.
SC applied to $ij$ and the full route gives
$\frac{p_{ij}(\lambda \vc)}{p_{ij}(\vc)} =\frac{p_{0n}(\lambda \vc)}{p_{0n}(\vc)}$.
Rearranging establishes RSI.
Next, suppose $C_{ij}(\vc')=C_{ij}(\vc)$ and $C_{kl}(\vc')=C_{kl}(\vc)$.
Both cost ratios equal one, so SC implies
$\frac{p_{ij}(\vc')}{p_{ij}(\vc)} =\frac{p_{kl}(\vc')}{p_{kl}(\vc)}$.
Rearranging establishes IIC.

\medskip\noindent We show that RSI and IIC imply SC.
Suppose that $p$ satisfies RSI and IIC, and fix $\vc,\vc'\in\mathbb{R}_{++}^n$ and trips $ij,kl$ such that
$\frac{C_{ij}(\vc')}{C_{ij}(\vc)} =\frac{C_{kl}(\vc')}{C_{kl}(\vc)} =\lambda>0$.
Define $\bar \vc=\vc'/\lambda$, which belongs to $\mathbb{R}_{++}^n$.
By homogeneity of trip costs,
$C_{ij}(\bar \vc)=C_{ij}(\vc)$ and $C_{kl}(\bar \vc)=C_{kl}(\vc)$.
IIC therefore gives
$\frac{p_{ij}(\bar \vc)}{p_{kl}(\bar \vc)} =\frac{p_{ij}(\vc)}{p_{kl}(\vc)}$.
Since $\vc'=\lambda\bar \vc$, RSI applied to $ij$ and $kl$ separately gives
$\frac{p_{ij}(\vc')}{p_{0n}(\vc')}=\frac{p_{ij}(\bar \vc)}{p_{0n}(\bar \vc)}$ and $\frac{p_{kl}(\vc')}{p_{0n}(\vc')}=\frac{p_{kl}(\bar \vc)}{p_{0n}(\bar \vc)}$.
All fares are positive, so division and the preceding IIC equality yield
$\frac{p_{ij}(\vc')}{p_{kl}(\vc')} =\frac{p_{ij}(\bar \vc)}{p_{kl}(\bar \vc)} =\frac{p_{ij}(\vc)}{p_{kl}(\vc)}$.
Equivalently, $p_{ij}(\vc')/p_{ij}(\vc)=p_{kl}(\vc')/p_{kl}(\vc)$, as required by SC.
This proves the equivalence for every $n\ge2$.

\subsection{Independence of the Axioms in Theorem~\ref{thm:alt}}\label{app:proof-indep-components}

For every fixed $n\ge3$, each of DP, FB, RSI, and IIC is independent of the other three.
The following four counterexamples establish this claim. Write $r_{ij}(\vc)=C_{ij}(\vc)/C_{0n}(\vc)$. Each rule is defined for all strictly positive cost vectors and all trips, including the full route.

\medskip\noindent We show that RSI can fail while DP, FB, and IIC hold.
Define
$p_{ij}(\vc)=\frac{C_{ij}(\vc)}{1+C_{ij}(\vc)}$.
IIC holds because each fare depends only on its own trip cost.
DP holds because
$\frac{p_{ij}(\vc)}{C_{ij}(\vc)}=\frac{1}{1+C_{ij}(\vc)}$
is decreasing in trip cost.
FB holds because $x/(1+x)$ is increasing for $x>0$ and $C_{ij}(\vc)\le C_{0n}(\vc)$.
To see why RSI fails for any $n\ge3$, take $\vc=(1,\ldots,1)$ and $\vc'=2\vc$.
Then
$\frac{p_{01}(\vc)}{p_{0n}(\vc)}=\frac{n+1}{2n}$ and $\frac{p_{01}(2\vc)}{p_{0n}(2\vc)}=\frac{2n+1}{3n}$.
The second ratio exceeds the first by $(n-1)/(6n)>0$, violating RSI.

\medskip\noindent We show that IIC can fail while DP, FB, and RSI hold.
Define
$p_{ij}(\vc)=g(r_{ij}(\vc))$, where $g(r)=r(2-r)$.
In particular, $p_{0n}(\vc)=g(1)=1$.
RSI holds because cost shares are unchanged by common scaling of all segment costs.
Since $0<g(r)\le1$ for $0<r\le1$, FB holds.
Moreover,
$\frac{p_{ij}(\vc)}{C_{ij}(\vc)} =\frac{2-r_{ij}(\vc)}{C_{0n}(\vc)}$,
which is decreasing in trip cost for fixed $\vc$, so DP holds.
To show that IIC fails, set $c_1=c'_1=1$ and $c_2=c'_2=2$, and let
$c_k=3/(n-2)$ and $c'_k=6/(n-2)$ for $k=3,\ldots,n$.
Both vectors are strictly positive, and $C_{0n}(\vc)=6$ while $C_{0n}(\vc')=9$.
The costs of trips $01$ and $12$ remain equal to $1$ and $2$, respectively, but
$\frac{p_{01}(\vc)}{p_{12}(\vc)}=\frac{g(1/6)}{g(1/3)}=\frac{11}{20}$ and $\frac{p_{01}(\vc')}{p_{12}(\vc')}=\frac{g(1/9)}{g(2/9)}=\frac{17}{32}$.
The two fare ratios differ, violating IIC.

\medskip\noindent We show that DP can fail while FB, RSI, and IIC hold.
Define $p_{ij}(\vc)=C_{ij}(\vc)^2$.
Its relative fares are $r_{ij}(\vc)^2$, so RSI holds.
Its pairwise fare ratios are $[C_{ij}(\vc)/C_{kl}(\vc)]^2$, so IIC holds.
Since $C_{ij}(\vc)\le C_{0n}(\vc)$, FB holds as well.
The fare per unit cost $p_{ij}(\vc)/C_{ij}(\vc)=C_{ij}(\vc)$ increases strictly with trip cost.
Comparing any proper trip with the full route therefore violates DP.

\medskip\noindent We show that FB can fail while DP, RSI, and IIC hold.
Define $p_{ij}(\vc)=C_{ij}(\vc)^{-1}$.
Its relative fares are $r_{ij}(\vc)^{-1}$, so RSI holds, and its pairwise fare ratios are $C_{kl}(\vc)/C_{ij}(\vc)$, so IIC holds.
The fare per unit cost $p_{ij}(\vc)/C_{ij}(\vc)=C_{ij}(\vc)^{-2}$ is decreasing in trip cost, establishing DP.
For every proper trip, $C_{ij}(\vc)<C_{0n}(\vc)$ implies
$p_{ij}(\vc)>p_{0n}(\vc)$, violating FB.

\section{Empirical Construction and Additional Results}\label{sec:empirical-audit}
\begingroup\widowpenalty=10000\clubpenalty=10000

\subsection{Additional Details on Sample Construction}\label{sec:sources-dates-mileage}

To reduce omissions from any single day's list, the candidate services are drawn from the 12306 train directories dated October 16--30, 2026, supplemented by services found in fare queries. The directory for October 27 alone omits some services for which published fares are observed. Duplicate listings of the same service are consolidated, while services in opposite directions remain distinct. The candidate list is used to locate services to query; only services with observed fares enter the collected sample. Each seat class and each combination of sleeper class and berth position is treated as a separate product. Table~\ref{tab:origin-dates} groups fare observations by the service's departure date from its first station.

\begin{table}[htbp]\centering\footnotesize\singlespacing
\caption{Collected Published Fares by Service Origin Date}\label{tab:origin-dates}
\begin{tabular}{lrrrr}\toprule
\colheading{Origin date} & \colheading{Fares} & \colheading{Service--OD pairs} & \colheading{Services} & \colheading{Fare share (\%)} \\\midrule
2026-10-24 & 1,813 & 623 & 23 & 0.08 \\
2026-10-25 & 42,910 & 15,092 & 619 & 1.98 \\
2026-10-26 & 67,970 & 17,336 & 375 & 3.14 \\
2026-10-27 & 2,046,161 & 628,573 & 10,495 & 94.57 \\
2026-10-28 & 3,889 & 1,029 & 26 & 0.18 \\
2026-10-29 & 312 & 122 & 8 & 0.01 \\
2026-10-30 & 482 & 141 & 24 & 0.02 \\
\bottomrule\end{tabular}
\begin{minipage}{\textwidth}\footnotesize\textit{Notes:} The table reports all 2,163,537 raw fare observations, before mileage matching and application of the estimation-sample restrictions. Origin date is the departure date from the first station. Service--OD pairs and services are counted within each origin date.\end{minipage}
\end{table}

Trip distances are obtained from Lulutong version 5.3.4.20261024. A match requires the complete ordered stop sequence to agree with the 12306 timetable and any available operating calendar to be consistent with the origin date. We exclude decreasing cumulative mileages, trips containing nonpositive distances between adjacent stops, and distances that contradict the provider's route-mileage records.

The requirement of at least two different trip lengths applies separately to each service and product. Two fares for trips of the same length do not meet this requirement. After this restriction and the four-stop requirement, the sample contains 2,032,961 fares.

\FloatBarrier

\subsection{Estimates by Number of Segments}\label{sec:segment-details}

Table~\ref{tab:exact-segment-count} reports estimates at every observed segment count, including the sparse cells omitted from Figure~\ref{fig:alpha-by-n}, together with the number of services and fare observations. Confidence intervals for cells with very few services may be unreliable; n/a indicates that the service-clustered variance cannot be estimated for a single-service cell.

\begingroup\footnotesize\singlespacing\setlength{\tabcolsep}{3pt}
\begin{longtable}{rrrrrrrrr}
\caption{Benchmark Seat Estimates by Number of Segments}\label{tab:exact-segment-count}\\
\toprule
 & \multicolumn{4}{c}{Panel A. High-speed second class} & \multicolumn{4}{c}{Panel B. Conventional hard seat} \\
\cmidrule(lr){2-5}\cmidrule(lr){6-9}
\colheading{$n$} & \colheading{Services} & \colheading{Fares} & \colheading{$\hat\alpha$} & \colheading{95\% confidence interval} & \colheading{Services} & \colheading{Fares} & \colheading{$\hat\alpha$} & \colheading{95\% confidence interval} \\\midrule
\endfirsthead
\multicolumn{9}{l}{\textit{Table \thetable\ continued}}\\
\toprule
 & \multicolumn{4}{c}{Panel A. High-speed second class} & \multicolumn{4}{c}{Panel B. Conventional hard seat} \\
\cmidrule(lr){2-5}\cmidrule(lr){6-9}
\colheading{$n$} & \colheading{Services} & \colheading{Fares} & \colheading{$\hat\alpha$} & \colheading{95\% confidence interval} & \colheading{Services} & \colheading{Fares} & \colheading{$\hat\alpha$} & \colheading{95\% confidence interval} \\\midrule
\endhead
\midrule\multicolumn{9}{r}{\textit{Continued on next page}}\\
\endfoot
\bottomrule\endlastfoot
3 & 837 & 4,974 & 0.885 & [0.847, 0.923] & 61 & 339 & 0.723 & [0.664, 0.782] \\
4 & 926 & 9,230 & 0.919 & [0.892, 0.946] & 70 & 647 & 0.695 & [0.637, 0.753] \\
5 & 838 & 12,483 & 0.916 & [0.897, 0.935] & 69 & 975 & 0.727 & [0.674, 0.779] \\
6 & 679 & 14,139 & 0.929 & [0.912, 0.945] & 65 & 1,299 & 0.718 & [0.676, 0.761] \\
7 & 692 & 19,234 & 0.944 & [0.929, 0.960] & 70 & 1,810 & 0.758 & [0.730, 0.785] \\
8 & 557 & 19,848 & 0.957 & [0.947, 0.967] & 50 & 1,590 & 0.769 & [0.739, 0.799] \\
9 & 484 & 21,653 & 0.976 & [0.969, 0.984] & 47 & 1,968 & 0.775 & [0.746, 0.804] \\
10 & 410 & 22,300 & 0.970 & [0.960, 0.980] & 63 & 2,816 & 0.786 & [0.762, 0.809] \\
11 & 342 & 22,305 & 0.979 & [0.971, 0.986] & 39 & 2,450 & 0.816 & [0.798, 0.833] \\
12 & 262 & 20,271 & 0.985 & [0.978, 0.992] & 57 & 3,949 & 0.816 & [0.798, 0.834] \\
13 & 256 & 23,142 & 0.971 & [0.956, 0.987] & 56 & 4,840 & 0.829 & [0.818, 0.840] \\
14 & 186 & 19,451 & 0.987 & [0.981, 0.994] & 44 & 4,343 & 0.820 & [0.806, 0.833] \\
15 & 168 & 20,024 & 0.994 & [0.987, 1.000] & 51 & 5,515 & 0.828 & [0.817, 0.839] \\
16 & 122 & 16,584 & 0.998 & [0.990, 1.005] & 42 & 5,169 & 0.835 & [0.825, 0.845] \\
17 & 110 & 16,820 & 0.989 & [0.981, 0.997] & 34 & 5,006 & 0.835 & [0.820, 0.850] \\
18 & 100 & 16,904 & 0.988 & [0.981, 0.996] & 31 & 5,047 & 0.833 & [0.823, 0.843] \\
19 & 90 & 17,096 & 0.988 & [0.981, 0.996] & 40 & 6,785 & 0.839 & [0.831, 0.847] \\
20 & 104 & 21,835 & 0.970 & [0.951, 0.988] & 34 & 6,184 & 0.836 & [0.826, 0.845] \\
21 & 74 & 16,969 & 1.000 & [0.994, 1.007] & 38 & 8,294 & 0.837 & [0.829, 0.846] \\
22 & 66 & 16,691 & 0.980 & [0.967, 0.994] & 33 & 7,463 & 0.825 & [0.810, 0.840] \\
23 & 62 & 17,102 & 1.000 & [0.992, 1.008] & 28 & 7,396 & 0.837 & [0.830, 0.844] \\
24 & 46 & 13,699 & 0.996 & [0.988, 1.003] & 23 & 6,082 & 0.840 & [0.833, 0.847] \\
25 & 40 & 12,779 & 1.003 & [0.993, 1.012] & 24 & 6,415 & 0.837 & [0.828, 0.846] \\
26 & 39 & 13,685 & 0.998 & [0.992, 1.004] & 17 & 5,896 & 0.837 & [0.830, 0.844] \\
27 & 20 & 7,559 & 1.002 & [0.989, 1.014] & 12 & 4,356 & 0.837 & [0.827, 0.847] \\
28 & 13 & 4,865 & 0.996 & [0.979, 1.012] & 14 & 5,657 & 0.838 & [0.830, 0.846] \\
29 & 11 & 4,784 & 0.995 & [0.983, 1.008] & 13 & 4,467 & 0.833 & [0.822, 0.845] \\
30 & 10 & 4,646 & 0.998 & [0.973, 1.023] & 18 & 6,762 & 0.830 & [0.820, 0.841] \\
31 & 4 & 1,982 & 1.002 & [0.953, 1.051] & 8 & 3,480 & 0.840 & [0.834, 0.846] \\
32 & 2 & 1,056 & 1.000 & [0.918, 1.082] & 10 & 4,628 & 0.838 & [0.829, 0.847] \\
33 & 3 & 1,682 & 1.013 & [0.932, 1.094] & 6 & 2,902 & 0.833 & [0.815, 0.851] \\
34 & 1 & 593 & 0.986 & n/a & 6 & 2,906 & 0.835 & [0.827, 0.843] \\
35 & 1 & 615 & 0.995 & n/a & 3 & 1,890 & 0.837 & [0.826, 0.848] \\
36 & 3 & 1,998 & 0.997 & [0.984, 1.009] & 3 & 1,998 & 0.836 & [0.810, 0.863] \\
37 & 1 & 703 & 0.970 & n/a & 0 & 0 & --- & --- \\
38 & 1 & 740 & 0.994 & n/a & 1 & 741 & 0.839 & n/a \\
40 & 0 & 0 & --- & --- & 1 & 820 & 0.830 & n/a \\
41 & 0 & 0 & --- & --- & 1 & 860 & 0.819 & n/a \\
43 & 0 & 0 & --- & --- & 1 & 946 & 0.840 & n/a \\
48 & 0 & 0 & --- & --- & 1 & 1,176 & 0.832 & n/a \\
\end{longtable}
\endgroup
\FloatBarrier

\subsection{Detailed Results by Product Class}\label{sec:all-class-details}

Table~\ref{tab:all-class-details} gives the estimates underlying Table~\ref{tab:all-seat-classes}. Each row uses all eligible fares for one product within one service category, with service fixed effects and standard errors clustered by service and unordered station pair. Cells with very few services may have unreliable confidence intervals. All 66 observed category--product combinations in the seven high-speed and conventional categories are reported; a service may appear in several product samples.

\begingroup\footnotesize\singlespacing\setlength{\tabcolsep}{3pt}
\begin{longtable}{llrrrrr}
\caption{Detailed Product-Class Estimates by Service Category}\label{tab:all-class-details}\\
\toprule \colheading{Category} & \colheading{Product} & \colheading{Fares} & \colheading{Services} & \colheading{$\hat\alpha$} & \colheading{95\% confidence interval} & \colheading{Within $R^2$} \\\midrule
\endfirsthead
\multicolumn{7}{c}{\tablename\ \thetable: Detailed Product-Class Estimates (continued)}\\
\toprule \colheading{Category} & \colheading{Product} & \colheading{Fares} & \colheading{Services} & \colheading{$\hat\alpha$} & \colheading{95\% confidence interval} & \colheading{Within $R^2$} \\\midrule
\endhead
\midrule\multicolumn{7}{r}{Continued on next page}\\
\endfoot
\bottomrule
\endlastfoot
G & Second class & 272,269 & 3,800 & 0.993 & [0.988, 0.997] & 0.983 \\
G & First class & 272,172 & 3,794 & 0.994 & [0.990, 0.998] & 0.984 \\
G & Business class & 251,837 & 3,473 & 0.998 & [0.994, 1.003] & 0.979 \\
G & Premium first class & 7,613 & 177 & 0.993 & [0.978, 1.008] & 0.979 \\
G & Superior class & 15,104 & 231 & 0.991 & [0.979, 1.004] & 0.980 \\
G & Multi-function seat & 178 & 16 & 0.876 & [0.765, 0.987] & 0.980 \\
G & EMU sleeper, upper & 97 & 6 & 0.630 & [0.544, 0.715] & 0.923 \\
G & EMU sleeper, lower & 97 & 6 & 0.624 & [0.534, 0.715] & 0.920 \\
\addlinespace[3pt]
D & Second class & 120,712 & 2,044 & 0.984 & [0.979, 0.989] & 0.988 \\
D & First class & 113,017 & 1,860 & 0.985 & [0.980, 0.991] & 0.988 \\
D & Business class & 6,295 & 218 & 0.963 & [0.943, 0.982] & 0.970 \\
D & Premium first class & 224 & 10 & 0.950 & [0.888, 1.013] & 0.987 \\
D & Superior class & 959 & 62 & 0.845 & [0.754, 0.936] & 0.928 \\
D & EMU sleeper, upper & 1,427 & 49 & 0.511 & [0.460, 0.562] & 0.777 \\
D & EMU sleeper, lower & 1,427 & 49 & 0.511 & [0.460, 0.562] & 0.777 \\
D & First-class sleeper, upper & 6,071 & 113 & 0.494 & [0.463, 0.525] & 0.768 \\
D & First-class sleeper, lower & 6,071 & 113 & 0.495 & [0.464, 0.527] & 0.769 \\
D & Second-class sleeper, upper & 6,071 & 113 & 0.495 & [0.464, 0.527] & 0.769 \\
D & Second-class sleeper, middle & 6,071 & 113 & 0.494 & [0.463, 0.526] & 0.768 \\
D & Second-class sleeper, lower & 6,071 & 113 & 0.495 & [0.463, 0.526] & 0.768 \\
\addlinespace[3pt]
C & Second class & 47,460 & 1,716 & 0.878 & [0.859, 0.898] & 0.948 \\
C & First class & 27,737 & 1,284 & 0.909 & [0.886, 0.931] & 0.956 \\
C & Business class & 9,590 & 477 & 0.951 & [0.919, 0.983] & 0.969 \\
C & Premium first class & 649 & 40 & 0.932 & [0.855, 1.010] & 0.966 \\
C & Superior class & 799 & 48 & 0.878 & [0.813, 0.942] & 0.950 \\
C & First-class sleeper, upper & 249 & 9 & 0.201 & [0.150, 0.252] & 0.534 \\
C & First-class sleeper, lower & 249 & 9 & 0.201 & [0.150, 0.252] & 0.534 \\
C & Second-class sleeper, upper & 249 & 9 & 0.201 & [0.150, 0.252] & 0.534 \\
C & Second-class sleeper, middle & 249 & 9 & 0.201 & [0.150, 0.251] & 0.534 \\
C & Second-class sleeper, lower & 249 & 9 & 0.201 & [0.150, 0.253] & 0.534 \\
\addlinespace[3pt]
T & Hard seat & 13,041 & 96 & 0.837 & [0.830, 0.844] & 0.991 \\
T & Soft seat & 112 & 6 & 0.748 & [0.667, 0.829] & 0.972 \\
T & First-class soft seat & 20 & 2 & 0.940 & [0.871, 1.010] & 0.999 \\
T & Second-class soft seat & 20 & 2 & 0.930 & [0.848, 1.011] & 0.999 \\
T & Hard sleeper, upper & 12,893 & 85 & 0.581 & [0.563, 0.598] & 0.927 \\
T & Hard sleeper, middle & 12,893 & 85 & 0.567 & [0.549, 0.585] & 0.920 \\
T & Hard sleeper, lower & 12,893 & 85 & 0.564 & [0.546, 0.582] & 0.917 \\
T & Soft sleeper, upper & 12,322 & 77 & 0.607 & [0.592, 0.623] & 0.934 \\
T & Soft sleeper, lower & 12,322 & 77 & 0.602 & [0.586, 0.618] & 0.929 \\
T & Deluxe soft sleeper, upper & 288 & 4 & 0.598 & [0.347, 0.849] & 0.895 \\
T & Deluxe soft sleeper, lower & 288 & 4 & 0.592 & [0.337, 0.847] & 0.889 \\
\addlinespace[3pt]
Z & Hard seat & 16,134 & 112 & 0.835 & [0.826, 0.844] & 0.991 \\
Z & Soft seat & 658 & 12 & 0.862 & [0.857, 0.867] & 0.997 \\
Z & Hard sleeper, upper & 16,529 & 122 & 0.619 & [0.602, 0.636] & 0.941 \\
Z & Hard sleeper, middle & 16,529 & 122 & 0.607 & [0.590, 0.624] & 0.936 \\
Z & Hard sleeper, lower & 16,529 & 122 & 0.605 & [0.588, 0.623] & 0.933 \\
Z & Soft sleeper, upper & 16,453 & 124 & 0.635 & [0.618, 0.652] & 0.940 \\
Z & Soft sleeper, lower & 16,453 & 124 & 0.631 & [0.613, 0.648] & 0.937 \\
Z & Deluxe soft sleeper, upper & 3,864 & 36 & 0.630 & [0.601, 0.659] & 0.932 \\
Z & Deluxe soft sleeper, lower & 3,864 & 36 & 0.624 & [0.595, 0.653] & 0.928 \\
\addlinespace[3pt]
K & Hard seat & 109,783 & 778 & 0.832 & [0.827, 0.837] & 0.988 \\
K & Soft seat & 661 & 21 & 0.801 & [0.758, 0.844] & 0.968 \\
K & Hard sleeper, upper & 106,587 & 647 & 0.545 & [0.536, 0.553] & 0.912 \\
K & Hard sleeper, middle & 106,587 & 647 & 0.529 & [0.520, 0.538] & 0.904 \\
K & Hard sleeper, lower & 106,588 & 647 & 0.526 & [0.517, 0.535] & 0.899 \\
K & Soft sleeper, upper & 102,223 & 572 & 0.567 & [0.558, 0.576] & 0.917 \\
K & Soft sleeper, lower & 102,223 & 572 & 0.561 & [0.552, 0.570] & 0.911 \\
K & Deluxe soft sleeper, upper & 42 & 2 & 0.428 & [0.080, 0.776] & 0.934 \\
K & Deluxe soft sleeper, lower & 42 & 2 & 0.415 & [0.061, 0.769] & 0.926 \\
\addlinespace[3pt]
Numeric & Hard seat & 6,909 & 198 & 0.733 & [0.706, 0.760] & 0.926 \\
Numeric & Soft seat & 42 & 4 & 0.803 & [0.691, 0.915] & 0.982 \\
Numeric & Hard sleeper, upper & 1,518 & 25 & 0.345 & [0.257, 0.433] & 0.786 \\
Numeric & Hard sleeper, middle & 1,518 & 25 & 0.327 & [0.240, 0.415] & 0.771 \\
Numeric & Hard sleeper, lower & 1,518 & 25 & 0.321 & [0.232, 0.410] & 0.760 \\
Numeric & Soft sleeper, upper & 1,003 & 13 & 0.406 & [0.296, 0.515] & 0.817 \\
Numeric & Soft sleeper, lower & 1,003 & 13 & 0.396 & [0.286, 0.507] & 0.805 \\
\end{longtable}
\endgroup

\FloatBarrier

\subsection{Seat--Sleeper Comparisons on Common Services}\label{sec:common-service-details}

For each comparison in Table~\ref{tab:common-service-sleepers}, we intersect the sets of services represented in the original seat and sleeper estimation samples. Both products must satisfy the original requirement of fares at two or more distinct distances within a service. We then retain every original fare observation for each product on those services. This selection fixes the service set; it does not require identical OD observations or impose an additional distance range. Each regression uses the service fixed effects and inference procedure in Section~\ref{sec:estimand-new}.

Table~\ref{tab:common-service-details} reports the individual product estimates. Full-sample estimates and their uncertainty appear in Table~\ref{tab:all-class-details}. The route-length medians use the distance between the first and last scheduled stations, with equal weight for each service with available full-route mileage.

\begingroup\footnotesize\singlespacing\setlength{\tabcolsep}{3pt}
\begin{longtable}{lrrrrr}
\caption{Detailed Seat--Sleeper Estimates on Common Services}\label{tab:common-service-details}\\
\toprule
\colheading{Category and sleeper} & \colheading{Services} & \colheading{Seat fares} & \colheading{Sleeper fares} & \colheading{Seat $\hat\alpha$} & \colheading{Sleeper $\hat\alpha$} \\\midrule
\endfirsthead
\multicolumn{6}{l}{\textit{Table \thetable\ continued}}\\
\toprule
\colheading{Category and sleeper} & \colheading{Services} & \colheading{Seat fares} & \colheading{Sleeper fares} & \colheading{Seat $\hat\alpha$} & \colheading{Sleeper $\hat\alpha$} \\\midrule
\endhead
\midrule\multicolumn{6}{r}{\textit{Continued on next page}}\\
\endfoot
\bottomrule
\multicolumn{6}{p{0.98\textwidth}}{\textit{Notes:} 95\% confidence intervals are below the estimates. Seat denotes second class for G/D/C and hard seat for conventional services.}\\
\endlastfoot
G: EMU, upper & 6 & 97 & 97 & 0.788 & 0.630 \\*
 & & & & {\scriptsize [0.573, 1.002]} & {\scriptsize [0.544, 0.715]} \\
G: EMU, lower & 6 & 97 & 97 & 0.788 & 0.624 \\*
 & & & & {\scriptsize [0.573, 1.002]} & {\scriptsize [0.534, 0.715]} \\
\addlinespace[1pt]
D: EMU, upper & 47 & 1,378 & 1,378 & 0.945 & 0.518 \\*
 & & & & {\scriptsize [0.924, 0.966]} & {\scriptsize [0.465, 0.571]} \\
D: EMU, lower & 47 & 1,378 & 1,378 & 0.945 & 0.518 \\*
 & & & & {\scriptsize [0.924, 0.966]} & {\scriptsize [0.465, 0.571]} \\
D: First class, upper & 113 & 6,071 & 6,071 & 0.995 & 0.494 \\*
 & & & & {\scriptsize [0.991, 0.998]} & {\scriptsize [0.463, 0.525]} \\
D: First class, lower & 113 & 6,071 & 6,071 & 0.995 & 0.495 \\*
 & & & & {\scriptsize [0.991, 0.998]} & {\scriptsize [0.464, 0.527]} \\
D: Second class, upper & 113 & 6,071 & 6,071 & 0.995 & 0.495 \\*
 & & & & {\scriptsize [0.991, 0.998]} & {\scriptsize [0.464, 0.527]} \\
D: Second class, middle & 113 & 6,071 & 6,071 & 0.995 & 0.494 \\*
 & & & & {\scriptsize [0.991, 0.998]} & {\scriptsize [0.463, 0.526]} \\
D: Second class, lower & 113 & 6,071 & 6,071 & 0.995 & 0.495 \\*
 & & & & {\scriptsize [0.991, 0.998]} & {\scriptsize [0.463, 0.526]} \\
\addlinespace[1pt]
C: First class, upper & 9 & 249 & 249 & 0.988 & 0.201 \\*
 & & & & {\scriptsize [0.976, 1.000]} & {\scriptsize [0.150, 0.252]} \\
C: First class, lower & 9 & 249 & 249 & 0.988 & 0.201 \\*
 & & & & {\scriptsize [0.976, 1.000]} & {\scriptsize [0.150, 0.252]} \\
C: Second class, upper & 9 & 249 & 249 & 0.988 & 0.201 \\*
 & & & & {\scriptsize [0.976, 1.000]} & {\scriptsize [0.150, 0.252]} \\
C: Second class, middle & 9 & 249 & 249 & 0.988 & 0.201 \\*
 & & & & {\scriptsize [0.976, 1.000]} & {\scriptsize [0.150, 0.251]} \\
C: Second class, lower & 9 & 249 & 249 & 0.988 & 0.201 \\*
 & & & & {\scriptsize [0.976, 1.000]} & {\scriptsize [0.150, 0.253]} \\
\addlinespace[1pt]
T: Hard sleeper, upper & 85 & 12,894 & 12,893 & 0.837 & 0.581 \\*
 & & & & {\scriptsize [0.830, 0.845]} & {\scriptsize [0.563, 0.598]} \\
T: Hard sleeper, middle & 85 & 12,894 & 12,893 & 0.837 & 0.567 \\*
 & & & & {\scriptsize [0.830, 0.845]} & {\scriptsize [0.549, 0.585]} \\
T: Hard sleeper, lower & 85 & 12,894 & 12,893 & 0.837 & 0.564 \\*
 & & & & {\scriptsize [0.830, 0.845]} & {\scriptsize [0.546, 0.582]} \\
T: Soft sleeper, upper & 77 & 12,322 & 12,322 & 0.839 & 0.607 \\*
 & & & & {\scriptsize [0.833, 0.846]} & {\scriptsize [0.592, 0.623]} \\
T: Soft sleeper, lower & 77 & 12,322 & 12,322 & 0.839 & 0.602 \\*
 & & & & {\scriptsize [0.833, 0.846]} & {\scriptsize [0.586, 0.618]} \\
\addlinespace[1pt]
Z: Hard sleeper, upper & 107 & 16,037 & 16,034 & 0.836 & 0.622 \\*
 & & & & {\scriptsize [0.827, 0.845]} & {\scriptsize [0.605, 0.639]} \\
Z: Hard sleeper, middle & 107 & 16,037 & 16,034 & 0.836 & 0.610 \\*
 & & & & {\scriptsize [0.827, 0.845]} & {\scriptsize [0.592, 0.627]} \\
Z: Hard sleeper, lower & 107 & 16,037 & 16,034 & 0.836 & 0.608 \\*
 & & & & {\scriptsize [0.827, 0.845]} & {\scriptsize [0.590, 0.626]} \\
Z: Soft sleeper, upper & 106 & 15,936 & 15,936 & 0.835 & 0.638 \\*
 & & & & {\scriptsize [0.826, 0.845]} & {\scriptsize [0.621, 0.656]} \\
Z: Soft sleeper, lower & 106 & 15,936 & 15,936 & 0.835 & 0.634 \\*
 & & & & {\scriptsize [0.826, 0.845]} & {\scriptsize [0.616, 0.652]} \\
\addlinespace[1pt]
K: Hard sleeper, upper & 638 & 106,355 & 106,353 & 0.835 & 0.545 \\*
 & & & & {\scriptsize [0.830, 0.840]} & {\scriptsize [0.536, 0.554]} \\
K: Hard sleeper, middle & 638 & 106,355 & 106,353 & 0.835 & 0.529 \\*
 & & & & {\scriptsize [0.830, 0.840]} & {\scriptsize [0.521, 0.538]} \\
K: Hard sleeper, lower & 638 & 106,355 & 106,354 & 0.835 & 0.526 \\*
 & & & & {\scriptsize [0.830, 0.840]} & {\scriptsize [0.517, 0.535]} \\
K: Soft sleeper, upper & 564 & 102,121 & 101,992 & 0.836 & 0.568 \\*
 & & & & {\scriptsize [0.832, 0.841]} & {\scriptsize [0.559, 0.576]} \\
K: Soft sleeper, lower & 564 & 102,121 & 101,992 & 0.836 & 0.561 \\*
 & & & & {\scriptsize [0.832, 0.841]} & {\scriptsize [0.552, 0.570]} \\
\addlinespace[1pt]
Numeric: Hard sleeper, upper & 25 & 1,518 & 1,518 & 0.832 & 0.345 \\*
 & & & & {\scriptsize [0.810, 0.853]} & {\scriptsize [0.257, 0.433]} \\
Numeric: Hard sleeper, middle & 25 & 1,518 & 1,518 & 0.832 & 0.327 \\*
 & & & & {\scriptsize [0.810, 0.853]} & {\scriptsize [0.240, 0.415]} \\
Numeric: Hard sleeper, lower & 25 & 1,518 & 1,518 & 0.832 & 0.321 \\*
 & & & & {\scriptsize [0.810, 0.853]} & {\scriptsize [0.232, 0.410]} \\
Numeric: Soft sleeper, upper & 13 & 1,003 & 1,003 & 0.828 & 0.406 \\*
 & & & & {\scriptsize [0.795, 0.861]} & {\scriptsize [0.296, 0.515]} \\
Numeric: Soft sleeper, lower & 13 & 1,003 & 1,003 & 0.828 & 0.396 \\*
 & & & & {\scriptsize [0.795, 0.861]} & {\scriptsize [0.286, 0.507]} \\
\end{longtable}
\endgroup
\FloatBarrier

\FloatBarrier

\endgroup

\clearpage
\let\section\mainsection

\end{document}